\documentclass[reprint,  onecolumn, aps, prd, superscriptaddress, nofootinbib]{revtex4-2}
\usepackage[english]{babel}
\usepackage{color}
\usepackage[normalem]{ulem}
\usepackage{amsmath,blkarray,amsfonts,hyperref}
\usepackage{physics}
\usepackage{epsfig}

\begin{document}
\title{Covariant Non-relativistic Boltzmann Equation in TTNC Spacetime: Keldysh Field Theory Approach}
\author{Arpita Mitra}
\affiliation{Centre for Theoretical Physics \& Natural
Philosophy, Mahidol University, Nakhonsawan Campus, Phayuha Khiri, Nakhonsawan 60130,
Thailand}

\author{Kitinan Pongsangangan}
\thanks{AM and KP contributed equally to this work.}
\affiliation{Department of Physics, Faculty of Science, Mahidol University 272 Rama VI Road, Ratchathewi District, Bangkok 10400, Thailand}

\begin{abstract}
Thermal transport in quantum many-body systems can be formulated within Keldysh field theory approach by exploiting the correspondence between temperature gradients and gravitational potentials. For non-relativistic systems, twistless torsional Newton–Cartan (TTNC) geometry provides a natural framework in which a spatially varying Luttinger potential can be encoded in the temporal torsion of the clock one-form. While thermal transport coefficients are commonly extracted from correlation functions, a kinetic description provides complementary insights into quasiparticle dynamics and collision processes. In this work, we derive a covariant Boltzmann equation for non-relativistic fermions in TTNC spacetime from the microscopic nonequilibrium Keldysh formalism. Employing a covariant Wigner transformation, a first-order gradient expansion, and the quasiparticle approximation, we obtain a kinetic equation incorporating the effects of twistless temporal torsion. As an application, we investigate thermal transport in a uniformly
rotating two dimensional electron gas with weak static
disorder. We obtain closed analytical expressions for
the longitudinal and transverse thermal conductivities in
the limit where the confining potential compensates for
the centrifugal force. We demonstrate that the Coriolis
force induces a thermal Hall response even in the absence
of an external magnetic field. For an energy-independent
relaxation time $\tau$, the ratio of the transverse and
longitudinal thermal conductivities takes the simple form
$\kappa_{12}/\kappa_{11}=2\Omega\tau$, where $\Omega$ is
the angular velocity of the rotating frame. The resulting
thermal Hall response is odd under reversal of the angular
velocity, whereas the longitudinal response is even.

\end{abstract}

\maketitle
\tableofcontents

\section{Introduction}

Newton-Cartan (NC) theory, a geometrization of non-relativistic gravity, has attracted renewed interest over the past decade as a covariant framework for non-relativistic counterpart of Einstein's general theory of relativity. Early developments demonstrated how NC geometry
could be obtained through a systematic gauging of the
Bargmann algebra \cite{Andringa:2010it}, with subsequent generalizations to
stringy Newton--Cartan gravity \cite{Andringa:2012uz}. However, obtaining a
covariant action principle that reproduces Newtonian gravity
in the presence of matter requires a more general geometric
framework \cite{Hartong:2022lsy}. More recent developments have led to distinct formulations of NC geometry, commonly referred to as type I and type II, arising from the gauging of the Bargmann algebra and the systematic large-\(c\) expansion of general relativity, respectively. Developments have also been driven by connections to non-relativistic field theories and holography, where NC geometry naturally emerges. In particular, Lifshitz and Schr\"odinger-invariant systems provide key applications \cite{Volovich:2009yh, Leigh:2009eb, Guica:2010sw, Taylor:2015glc}. These developments have established NC geometry
as a natural covariant framework for describing non-relativistic
gravity and Galilean-invariant field theories, while also
providing systematic connections with relativistic gravity
through large-$c$ expansions and null reductions. Furthermore, a major advance is the recognition that torsion plays a central role, extending NC geometry beyond the traditional torsionless formulation \cite{Christensen:2013lma, Bergshoeff:2014uea, Geracie:2015dea, Bergshoeff:2015ija, Banerjee:2016laq, Festuccia:2016awg, VandenBleeken:2017rij, Bergshoeff:2017dqq, Kluson:2019xuo, Mitra:2025vtd}. Of particular relevance to the present work is twistless torsional Newton–Cartan (TTNC) geometry, which accommodates spatial variations of the local clock rate while preserving a foliation by spatial hypersurfaces. This framework allows consistent coupling to matter and can accommodate gravitational effects or temperature gradients without requiring relativistic dynamics. 

In the context of condensed matter physics, the discovery of the surprising correspondence between gravity and the temperature gradient laid the foundation for thermal transport theory. This connection traces back to Tolman and Ehrenfest in their attempt to identify necessary conditions for gravitating systems to be in thermal equilibrium \cite{Tolman1930,TolmanEhrenfest1930}. Later, this concept was introduced to the condensed matter community by Luttinger in his seminal work on the theory of thermal transport coefficients \cite{Luttinger1964}.  This formulation maps a temperature gradient, a statistical force emerging in macroscopic systems, to a gravity, a mechanical force that can be incorporated directly into the system's microscopic Hamiltonian. It provides a powerful tool to calculate thermoelectric transport coefficients within linear response theory via the Kubo formula, also in the presence of torsion \cite{Shitade2014, Shitada2017}. In addition, this concept also provides a geometrical interpretation for thermal transport which bridges condensed matter physics with  general relativity. The generalization of the temperature gradient/gravity correspondence to non-relativistic systems was analyzed by Gromov and Abanov in Ref. \cite{GromovAbanov2015}. It was found that a temperature gradient can be mapped to a temporal torsion of a NC spacetime. Although the Kubo formalism provides a systematic framework for computing transport coefficients, its application to thermal transport requires particular care in separating equilibrium contributions from transport currents \cite{Tatara2015}.

A complementary approach is provided by the Boltzmann transport equation \cite{Boltzmann1970,Fritz2008a,Fritz2008b,Fritz2009,Fritz2011,Kitinan2020,Catelani&Aleiner2005}. This kinetic framework offers several practical advantages over the Kubo formalism; most notably, it yields a direct and intuitive physical picture of transport in terms of quasiparticle dynamics, scattering mechanisms, and relaxation processes. Conservation laws associated with microscopic symmetries can be systematically incorporated through the collision invariants of the Boltzmann equation. Furthermore, the Boltzmann equation is connected to the fundamental framework of nonequilibrium quantum field theory, which allows the collision integral to be derived systematically within perturbation theory~\cite{Nagaosa2006,kamenev2011,CalzettaHu2008}. Quantum effects and nonlinear responses, which have attracted renewed interest in recent years, can also be incorporated systematically within this formalism via higher-order gradient expansion ~\cite{Shindou&Balents2008, Nasu2026}. Recently, Matus et al.~\cite{Matus:2024kyg} developed a generally covariant,
frame-independent formulation of kinetic theory within torsionless NC geometry, incorporating the effects of
temporal torsion in the Liouville operator. Their formulation
also provides a resolution of the long-standing problem of
frame dependence in kinetic theory ~\cite{Mueller1972}.

Despite these developments, an important question concerns
how the covariant Boltzmann equation on a torsional
NC background emerges from a microscopic
non-equilibrium quantum field theory. In particular, a
systematic derivation within the Schwinger-Keldysh formalism
requires an understanding of how temporal torsion enters
the covariant Wigner transformation, the gradient expansion
of the Keldysh equation and the collision integral arising
from microscopic self-energies. These issues are particularly
relevant for thermal transport, where a spatially varying
Luttinger potential naturally induces temporal torsion. Extending the kinetic description to such backgrounds requires a careful treatment of the covariant Wigner transformation, the parallel transport of phase-space variables, and the gradient expansion of the Keldysh equation. A microscopic derivation also provides a systematic prescription for incorporating collision processes through the self-energies of the underlying quantum field theory. These considerations motivate the development of a kinetic framework for non-relativistic quantum field theory coupled to a TTNC geometry on the Schwinger-Keldysh contour. 

The main focus of this work is to derive a Galilean covariant Boltzmann equation for non-relativistic fermions coupled to a TTNC background, starting from microscopic nonequilibrium quantum field theory in the Keldysh formalism. We investigate how  temporal torsion modifies the geometric construction underlying the covariant Wigner transformation and the resulting kinetic equation. In particular, we demonstrate that the twistless condition
allows the particle equation of motion to be recast in
terms of an effective symmetric connection that preserves
the invariant spacetime volume measure, thereby facilitating
the construction of the covariant Wigner transformation. We subsequently incorporate a spatially varying Luttinger potential and derive the collision integral associated with elastic impurity scattering. As a physical application, we investigate thermal transport in a uniformly rotating two-dimensional electron gas with weak static disorder. In the limit where the confining potential compensates for the centrifugal force, we compute the longitudinal and transverse thermal conductivities and demonstrate the emergence of a thermal Hall response induced by the Coriolis force.

The remainder of this paper is organized as follows. In Sec. \ref{sec2}, we briefly review the derivation of the relativistic Boltzmann equation in curved spacetime within the Keldysh formalism, emphasizing the covariant Wigner transformation and the gradient expansion. In Sec. \ref{sec3}, we extend this construction to non-relativistic fermions in a torsionless NC background and derive the corresponding kinetic equation. Section \ref{sec4} is devoted to the generalization of this framework to TTNC geometry. We examine the modifications to the particle trajectories and the covariant Wigner transformation arising from temporal torsion and derive the resulting Boltzmann equation. In Sec. \ref{sec5}, we apply our formalism to thermal transport by introducing a Luttinger potential, deriving the collision integral for electron–impurity scattering, and computing the longitudinal and thermal Hall conductivities of a rotating two-dimensional electron gas. Finally, in Sec. \ref{sec6}, we summarize our results and discuss possible directions for future research.


\section{Review of Relativistic Boltzmann equation Derivation}\label{sec2}

The first-principles derivation of the Boltzmann equation in curved spacetime from the non-equilibrium quantum field theory was discussed previously in several papers for relativistic systems, for example, in Refs. \cite{Winter1985,CalzettaHabibHu1988,Lindner2008}. It is based on the introduction of the phase-space distribution function via the Wigner transformation, which is the most non-trivial step in the derivation. In this work, we adopt Winter's definition of the Wigner transformation \cite{Winter1985} and closely follow the derivation of the Boltzmann equation from Ref. \cite{Lindner2008}.  To make our paper self-contained, we first briefly review the framework developed in Ref.\cite{Lindner2008} for relativistic quantum kinetic theory.  Instead of starting from the Kadanoff-Baym equation \cite{KadanoffBaym1962} as in \cite{Lindner2008}, here we start from the Keldysh formalism \cite{Keldysh1965,kamenev2011}. This is a matter of choice which does not affect the final results. As the derivation for non-relativistic systems in NC spacetime can go through these steps with moderate modifications, this section sets the stage for the rest of the paper.

\begin{figure}[h]
		\includegraphics[width=0.8\textwidth]{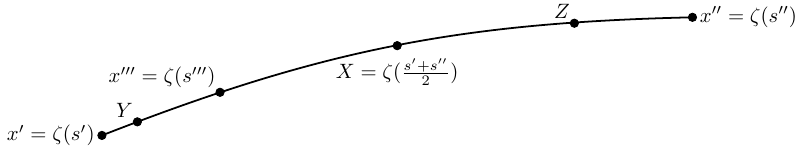}
		\caption{Arrangement of points on the geodesic relevant to the Keldysh equation.}
		\label{fig:geodesic}
\end{figure}

 The starting point of this approach is the Keldysh Green function $G^K(x,x')$ which is a two-point correlation
function encoding the statistical information of the system. It obeys the Keldysh equation, a generalization of the von-Neumann equation or Liouville equation. For collisionless problems, this reads as
\begin{equation}
[G_0^{-1}\overset{\circ}{,} G^K](x',x'') = 0.
\label{eq:vonNeumann}
\end{equation}
The collision integral can be taken into account in terms of self-energies showing up on the right hand side of the equation. Here $G_0^{-1}$ is the inverse of the bare Green function of a given problem.  In curved spacetime, the convolution is defined as
\begin{equation}
(G_0^{-1}\circ G^K) (x',x'') = \int dx''' \sqrt{-g_{x'''}} G_0^{-1}(x',x''')G^K(x''',x'').
\end{equation}
Here $dx \sqrt{-g_{x}}$ is the infinitesimal invariant volume element around $x$ in the manifold with the metric $g(x)$.
The commutator $[G_0^{-1} \overset{\circ}{,} G^K](x',x'') = (G_0^{-1} \circ G^K - G^K \circ G_0^{-1})(x',x'')$. To derive the Boltzmann equation, we map Eq.\eqref{eq:vonNeumann} to the Wigner space, a Fourier space corresponding to the relative coordinate of a bilocal function, and keep it expanded to the lowest-order in derivatives \cite{kamenev2011}. In a curved spacetime, however, it is not straightforward to define the relative vector and, consequently, the Wigner transformation. Vectors can be defined only in local tangent or cotangent spaces. Winter solved this problem in Ref. \cite{Winter1985} by suggesting that the Wigner transformation for a two-point function $F(x',x'')$ in a curved spacetime is given by
\begin{equation}
F(X,p_X) = \sqrt{-g_X}\int dr^{x'x''}_X e^{ip_Xr^{x'x''}_X}F(X,r^{x'x''}_X).
\end{equation}
We consider the geodesic $\zeta(s)$ with an affine parameter $s$, connecting the points $x' = \zeta(s')$ and $x''=\zeta(s'')$ on the spacetime manifold as shown in Fig. \ref{fig:geodesic}. The generalized midpoint is defined on the geodesic as
\begin{equation}
X = \zeta(\frac{s'+s''}{2}),
\end{equation}
and the relative coordinate is a vector in the tangent space of the midpoint $X$ and is given by
\begin{equation}
r_X^{x'x''} = (s'-s'')u\Big(\frac{s'+s''}{2}\Big).
\label{eq:relativecoordinate}
\end{equation}
The relative separation is encoded in the affine parameter
difference $s'-s''$, while the direction is specified by
the tangent vector
\begin{equation}
u^\alpha\left(\frac{s'+s''}{2}\right)
=
\left.\frac{d\zeta^\alpha(s)}{ds}
\right|_{s=\frac{s'+s''}{2}},
\end{equation}
which is parallel transported along the geodesic and
therefore obeys the geodesic equation
\begin{equation}
\frac{d u^\alpha}{d s} + \Gamma^\alpha_{\beta \gamma} u^\beta u^\gamma= 0, 
\end{equation}
with the Christoffel symbol $\Gamma^\alpha_{\beta \gamma}$. Here, the Greek indices $\alpha,\beta,\gamma$ denote the Lorentz indices running from 0 to $d$ for a $d+1$-dimensional spacetime. The Einstein summation convention is assumed.
The momentum $p_X$ is a cotangent vector in the cotangent space of the point $X$. The midpoint and the momentum $(X,p_X)$ together form a local phase-space in the curved manifold. The inverse Wigner transform, which maps a function from the phase space back to the real space, is given by
\begin{equation}
F(X,r^{x'x''}_X) = \frac{1}{\sqrt{-g_X}}\int \frac{dp_X}{(2\pi)^{d+1}} F(X,p_X) e^{-ip_Xr^{x'x''}_X}. 
\end{equation}
The Wigner transformation of the Keldysh equation Eq.\ref{eq:vonNeumann} involves three spacetime points $x'$, $x''$ and $x'''$, where $x'''$
is an arbitrary intermediate point appearing in the
convolution. We assume that these points lie within a
convex normal neighbourhood such that each pair is
connected by a unique geodesic. Each pair has its own midpoint and relative coordinate. Let the midpoint of $x'$ and $x'''$ be $Y=\zeta(\frac{s'+s'''}{2})$ and the midpoint of $x'''$ and $x''$ be $Z=\zeta(\frac{s'''+s''}{2})$ as illustrated in Fig.\ref{fig:geodesic}. The relative coordinate between $x'$ and $x'''$ is denoted by $y$ while that between $x'''$ and $x''$ is denoted $z$, respectively. Since the corresponding relative vectors belong to different tangent spaces, in order to perform the Wigner transformation, we need to parallel transport these
vectors to the common tangent space $T_X\mathcal M$.
Working within a local short-separation expansion and
neglecting higher-order curvature corrections, we obtain
\begin{equation}
\begin{aligned}
(Y^\alpha,y^\alpha) &\simeq (X^\alpha+\frac{1}{2}(r_X^{x'''x''})^\alpha, (r^{x'x'''}_X)^\alpha - \frac{1}{2}\Gamma^\alpha_{\beta \gamma} (r^{x'x'''}_X)^\beta(r^{x'''x''}_X)^\gamma ) \\ (Z^\alpha,z^\alpha) &\simeq  (X^\alpha+\frac{1}{2}(r_X^{x'''x'})^\alpha, (r^{x'''x''}_X)^\alpha - \frac{1}{2}\Gamma^\alpha_{\beta \gamma} (r^{x'''x''}_X)^\beta(r^{x'''x'}_X)^\gamma). 
\end{aligned}
\label{eq:y}
\end{equation}
Let us point out explicitly here that transporting $y$ and $z$ to the common midpoint $X$ requires the geodesic equation.

Next, we expand $G^{-1}(Y,y)$  around $(X,r_X^{x'''x''})$. This gives
\begin{equation}
G^{-1}(Y,y) \approx G^{-1}(X,r^{x'x'''}_X) + \frac{1}{2} (r_X^{x'''x''})^\alpha  \frac{D G^{-1}(X,r^{x'x'''}_X) }{D X^\alpha}.
\end{equation}
Here $\frac{D }{DX^\alpha} =  \frac{\partial  }{\partial X^\alpha}  - \Gamma^\beta_{\gamma \alpha} (r^{x'x'''}_X)^\gamma\frac{\partial }{\partial (r^{x'x'''}_X)^\beta}$ is known in the literature as the horizontal lift of the derivative in the tangent bundle \cite{Fonarev1994}.
Similarly, we get
\begin{equation}
G^K(Z,z) \approx  G^K(X,r^{x'''x''}_X) + \frac{1}{2} (r_X^{x'''x'})^\alpha  \frac{D G^K(X,r^{x'''x''}_X) }{D X^\alpha}. 
\end{equation}
Now that everything is defined locally at the common midpoint $X$ \footnote{We choose Riemann normal coordinates centred at $X$.
In these coordinates, the connection coefficients vanish at $X$, and the invariant volume measure around $X$ takes the form
\begin{equation*}
\sqrt{-g(x''')}\,d^{d+1}x'''
=
\sqrt{-g(X)}
\left[1+\mathcal O(R u^2)\right]
d^{d+1}u,
\end{equation*}
where $u=\exp_X^{-1}(x''')$ and $R$ schematically
denotes the curvature tensor. Since curvature corrections
are of higher order in the gradient expansion, we neglect
them in the following analysis.}, we are ready for a Wigner transform. Within the lowest order gradient approximation and by neglecting contributions from the Riemann curvature tensors which is of higher order in derivatives, we obtain

\begin{eqnarray}
\label{eq:collisionless}
(G^{-1}\circ G^K)(x',x'') \xrightarrow{WT} (G^{-1}\circ G^K)(X,p_X) &=& G^{-1}(X,p_X)G^K(X,p_X)  \nonumber \\ &&- \frac{i}{2} \left[ \frac{{\bar{D}} G^{-1}(X,p_X) }{{\bar{D}} X^\alpha}   \frac{\partial G^K(X,p_X)}{\partial (p_X)_\alpha} -\frac{\partial G^{-1}(X,p_X) }{\partial (p_X)_\alpha}   \frac{\bar{D}G^K(X,p_X)}{\bar{D} X^\alpha} \right], \nonumber\\
\end{eqnarray}
with $\frac{\bar{D}}{\bar{D} X^\alpha} = \frac{\partial }{\partial X^\alpha} + \Gamma_{\alpha \gamma}^\beta (p_X)_\beta \frac{\partial }{\partial (p_X)_\gamma}$, the horizontal lift of the derivative in the cotangent bundle \cite{Fonarev1994}. Here $G^{-1}(X,p_X)$ and $G^K(X,p_X)$ are the Wigner transform of the inverse Green function $G^{-1}(x',x'')$ and the Keldysh Green function $G^K(x',x'')$, respectively. The connection dependent contributions cancel because the Christoffel symbols are symmetric in their lower indices, leading to
\begin{eqnarray}
[G^{-1} \overset{\circ}{,} G^K] = 0 &\xrightarrow{WT}& \frac{\partial G^{-1}(X,p_X) }{\partial (p_X)_\alpha}  \frac{\partial G^K(X,p_X)}{\partial X^\alpha} - \frac{\partial G^{-1}(X,p_X)}{\partial X^\alpha} \frac{\partial G^K(X,p_X)}{\partial (p_X)_\alpha} = 0.
\end{eqnarray}

For the massless Klein-Gordon theory, as an example, we have $G^{-1}(X,p) = g_{\mu \nu}(X)p_X^\mu p_X^\nu+\mathcal{O}(\partial g)$. It gives, as expected, the relativistic kinetic theory for spinless bosons as
\begin{equation}
p_{X}^{\alpha} \left(\frac{\partial G^K(X,p_X)}{\partial X^\alpha} + \Gamma_{\alpha \gamma}^\beta (p_X)_\beta \frac{\partial G^K(X,p_X)}{\partial (p_X)_\gamma}  \right) = 0.
\end{equation}
Here we used the metric compatibility condition which gives
\begin{equation}
 -\frac{\partial G^{-1}(X,p_X)}{\partial X^\alpha} = - \frac{\partial g^{\beta \delta}}{\partial X^\alpha}(p_X)_\beta (p_X)_\delta + \mathcal{O}(\partial^2 g)=  2\Gamma^{\beta}_{\alpha \gamma}  g^{\gamma \delta}(X) (p_X)_\beta (p_X)_\delta + \mathcal{O}(\partial^2g). 
 \end{equation}
 
\section{Derivation of Non-relativistic Boltzmann equation in a torsionless Newton-Cartan Background}\label{sec3}

Here we will derive the frame-indifferent Boltzmann equation in NC spacetime  using the Keldysh formalism. We first discuss the torsionless case. The effects of torsion will be addressed in subsequent sections.

\subsection{Torsionless Newton-Cartan spacetime}
We consider a $d+1$ dimensional Newton-Cartan (NC) spacetime. It is a  manifold $\mathcal{M}$ with a local temporal covector $\tau_\mu$ and the inverse spatial metric $h^{\mu\nu}$ satisfying, 
\begin{equation}
\tau_{\alpha}h^{\alpha\beta}=0.
\end{equation}
In a torsionless NC background, $\tau$ is closed and has a zero curl, $\partial_{[\mu}\tau_{\nu]}=0$. Otherwise, it is torsional. Unlike a relativistic metric, \(h^{\mu\nu}\) has no inverse. To describe the geometry one needs to introduce auxiliary timelike vector $v^{\mu}$, and the spatial metric $h_{\mu\nu}$, 
such that
\begin{equation}\label{eq:invmet}
\tau_\mu v^\mu = -1, \hspace{0.5cm} h_{\mu\nu} v^{\nu}=0, \; \text{and} \hspace{0.5cm} h_{\mu\rho} h^{\rho\nu} - \tau_{\mu}v^{\nu} = \delta^{\nu}_{\mu}
\end{equation}
This structure was obtained by promoting flat space global Galilean symmetries to local gauge symmetries both at the Bargmann algebra \cite{Andringa:2010it} and Schr\"odinger field theory level \cite{Son:2005rv, Banerjee:2014pya,  Banerjee:2014nja, Geracie:2014nka}. In the gauging procedure, one must introduce a gauge field $A_\mu$, which serves as the connection associated with the central $U(1)$ generator $N$ (corresponding to particle number conservation) of the Bargmann algebra. Observe that the defining conditions in \eqref{eq:invmet} remain invariant under the redefinition of the fields according to
\begin{equation}
\tilde{v}^{\mu} = v^{\mu} + h^{\mu \nu} \vartheta_\nu \hspace{0.5 cm} \tilde{h}_{\mu \nu} = h_{\mu \nu} + 2\tau_{(\mu} h^{\rho\sigma}h_{|\sigma|\nu)}\vartheta_{\rho}  + \tau_{\mu} \tau_{\nu} h^{\rho \sigma} \vartheta_{\rho} \vartheta_{\sigma}. 
\label{eq:milbeboostvandh}
\end{equation}
The transformation in \eqref{eq:milbeboostvandh} is known as the Milne boost which is a local Galilean transformation from one reference frame to another without affecting the underlying spacetime. $\vartheta_{\nu}$ is the parameter associated with this transformation. Under the Milne boosts, the U(1) gauge field is not invariant but transforms as
\begin{equation}
\tilde{A}_\mu = A_{\mu} +  h_{\mu \rho} h^{\rho\nu} \vartheta_{\nu} + \frac{1}{2}  \tau_{\mu} h^{\nu \rho} \vartheta_{\nu} \vartheta_{\rho}.
\label{eq:milbeboostA}
\end{equation}

\subsection{Non-interacting Fermions}
As a concrete example, we consider a non-relativistic system of non-interacting fermions of mass $m$ coupled to a background NC geometry. In curved NC spacetime, the Schr\"odinger action takes the form
\begin{equation}
S = \int dx~ \mathfrak{e} \left( \frac{i}{2}v^\mu ( \bar{\psi} \mathcal{D}_\mu \psi -(\mathcal{D}_\mu  \bar{\psi})\psi)- \frac{h^{\mu\nu}}{2m}\mathcal{D}_\mu \bar{\psi}  \mathcal{D}_\nu \psi \right)
\label{eq:fermionaction}
\end{equation}
where $\mathfrak{e} = \sqrt{\det(\tau_\mu\tau_\nu + h_{\mu\nu})}$ denotes the invariant spacetime volume measure constructed from the NC geometric data. Here, the $U(1)$ gauge covariant derivative is defined as $\mathcal{D}_\mu = \partial_\mu - i m A_{\mu}$, where $A_\mu$ is the external gauge field coupled to the particle number current. Writing the temporal derivative in the symmetrized form ensures that the action is manifestly Hermitian on a general curved background. This action is invariant under coordinate reparametrization, U(1) gauge transformation as well as the Milne boost. 

The quadratic action in (\ref{eq:fermionaction}) can be written in a bilocal form as 
\begin{equation}
 S = \int dx'\, dx''\, \mathfrak{e}(x')\mathfrak{e}(x'')\, \bar{\psi}(x') G^{-1}(x',x'') \psi(x'')   
\end{equation}
Accordingly, the inverse Green function takes the covariant form
\begin{equation}
G^{-1}(x',x'')
= i v^\mu(x') \mathcal{D}'_\mu \delta_{\mathfrak{e}}(x',x'')
+ \frac{1}{2m\mathfrak{e}(x')} \mathcal{D}'_\mu \left[ \mathfrak{e}(x') h^{\mu\nu}(x') \mathcal{D}'_\nu \delta_{\mathfrak{e}}(x',x'') \right]
+ \frac{i}{2\mathfrak{e}(x')} \partial'_\mu \!\left[ \mathfrak{e}(x') v^\mu(x') \right] \delta_{\mathfrak{e}}(x',x''),
\label{eq:inverseGreenfunction}
\end{equation}
where $\mathcal{D}'_\mu$ acts on the coordinate $x'$, and the covariant Dirac delta distribution is defined as
\begin{equation}
\delta_{\mathfrak{e}}(x',x'') = \frac{\delta^{(d+1)}(x'-x'')}{\mathfrak{e}(x'')},
\end{equation}
so that we have $$\int dx''\, \mathfrak{e}(x'')\, \delta_{\mathfrak{e}}(x',x'') f(x'') = f(x')$$ for any scalar test function $f$. The final term in Eq.~(\ref{eq:inverseGreenfunction}), proportional to $\partial'_\mu[\mathfrak{e}(x') v^\mu(x')]$, originates from integrating by parts the symmetrized temporal derivative in Eq.~(\ref{eq:fermionaction}) and vanishes only for volume-preserving (divergence-free) clock flows.

The flat NC structure can be specified by \cite{Jensen2015,Surowka2026}
\begin{equation}
\tau_\mu =- \delta^0_\mu,\quad h^{\mu\nu} = \delta^{\mu}_i\delta^{\nu}_j \delta_{ij},\quad v^\mu = \delta^\mu_0,\quad A_\mu = 0    
\end{equation}
where Latin indices $i,j,\dots$ represent spatial coordinates. The inverse Green function in this case reduces to,
\begin{equation}
G^{-1}_0(x',x'')=\left(i\partial_{t'}+
\frac{\nabla_{x'}^2}{2m}\right)
\delta^{(d+1)}(x'-x'')
\label{eq:bareIGFinflatNC}
\end{equation}
In a reference frame rotating with a constant angular
velocity $\vec{\Omega}=\Omega\hat{z}$ about the $z$-axis, the Newton-Cartan structure is specified by \cite{Roberts2015} 
$$\tau_\mu =- \delta^0_\mu,\quad ~\,h^{\mu\nu} = \delta^{\mu}_i\delta^{\nu}_j \delta_{ij},\quad~\, v^\mu = \delta^\mu_0 + \delta^{\mu}_i\Omega \epsilon_{ijz} x_j,\quad~ \,A_\mu = 0$$
As the action is invariant under the Milne boost, Eqs. \eqref{eq:milbeboostvandh}, \eqref{eq:milbeboostA}, the effect of the rotating frame can be simulated by the external gauge field $A_\mu=-\delta_{\mu i}\Omega\epsilon_{ijz}x_j-\frac{1}{2}\tau_\mu \Omega^2 x^2$. Here $x^2=\delta_{ij}x_ix_j$, where w The first term is associated with the Coriolis force which play the role of the Lorentz force on a charge particle in a uniform magnetic field. The second term accounts for the centrifugal force, which corresponds to an inverted harmonic potential. Its effect can be compensated by introducing an
appropriate external harmonic confining potential. The connection between rotation and electromagnetic field has been discussed earlier, for example, in Ref.\cite{Nakagawa1956,Cooper2008}. Here we see it from the lens of the NC formalism. It turns out that, for the derivation of the Boltzmann equation, it is more convenient to work with the fictitious gauge fields. Thus, we specify the NC spacetime with 2 spatial dimensions for a rotating frame by 
\begin{equation}
\tau_\mu =- \delta^0_\mu, \hspace{0.3cm} h^{\mu\nu} = \delta^{\mu}_i\delta^{\nu}_j \delta_{ij},\hspace{0.3cm}  v^\mu = \delta^\mu_0, \hspace{0.3cm} A_\mu =- \delta_{\mu i}\Omega\epsilon_{ijz}x_j-\frac{1}{2}\tau_\mu \Omega^2 x_i^2. 
\label{eq:NCrotatingframe}
\end{equation}
It should be noted that, for both choices, the inverse of the bare Green function is given by
\begin{equation}\label{bareG_R}
\begin{aligned}
G_0^{-1}(x',x'')={}&\left[i\partial_{0'}
+i\Omega\epsilon_{ijz}x'_j\partial_{i'}
+\frac{1}{2m}\partial_{i'}\partial_{i'}
\right]\delta^{(d+1)}(x'-x'')
\\[2mm]={}&\left[i\partial_{0'}+\frac m2\Omega^2 x_i'^2
+\frac{1}{2m}\left(\partial_{i'}+im\Omega\epsilon_{ijz}x'_j
\right)^2\right]
\delta^{(d+1)}(x'-x'').
\end{aligned}
\end{equation}

\subsection{Boltzmann equation in torsionless NC background}
Although the underlying background geometry differs, deriving the Boltzmann transport equation from the Keldysh equation proceeds largely unchanged. The principal modification is that coupling to the Bargmann gauge field requires incorporating the Schwinger phase~\cite{Schwinger1951} into the Wigner transformation so that gauge invariance is preserved - a point noted earlier, for example, in Refs.~\cite{Gorbar2017,pongsangangan2025} for relativistic charged particles in a uniform magnetic field. Similar to the relativistic case in the previous section, to evaluate the convolution of two bilocal functions, we consider three spacetime points \(x'\), \(x''\), and \(x'''\) lying within a convex normal neighbourhood. Each pair of points is connected by a unique geodesic. We denote by \(X\) the geodesic midpoint of \(x'\) and \(x''\), by \(Y\) the midpoint of \(x'\) and \(x'''\), and by \(Z\) the midpoint of \(x'''\) and \(x''\). The corresponding relative tangent vectors are denoted by \(r_X\equiv r_X^{x'x''}\), \(y\equiv r_Y^{x'x'''}\), and \(z\equiv r_Z^{x'''x''}\), respectively. The subscripts indicate the tangent spaces in which these vectors are defined. Since the Wigner transformation of the convolution requires all quantities to be expressed at the common midpoint \(X\), we parallel-transport the relative vectors \(y\) and \(z\) to \(T_X\mathcal M\). Their transported representatives are denoted by \(r_X^{x'x'''}\) and \(r_X^{x'''x''}\), respectively. Within the local short-separation expansion, the three relative vectors satisfy \(r_X^{x'x''}=r_X^{x'x'''}+r_X^{x'''x''}+O(\ell^2)\), where \(\ell\) characterizes the separation between the spacetime points. All subsequent expansions are performed about \(X\), with the relative vectors expressed in its tangent space.

The Wigner transformation of a bilocal function $F(X, r_X)$ expressed using its midpoint coordinate $X$ and relative tangent vector $r_X$ in NC background is therefore defined as
\begin{equation}
F(X,p_X) = \int \mathfrak{e}_X~dr^{x'x''}_X e^{ip_Xr^{x'x''}_X + i\phi(X,r^{x'x''}_{X})}F(X,r^{x'x''}_X),
\label{eq:WTNC}
\end{equation}
where $\mathfrak{e}_X$ is the invariant spacetime volume measure evaluated at the midpoint $X$. $\phi(X,r^{x'x''}_{X})$ is the Schwinger phase factor
\begin{equation}
\phi(X, r_X^{x'x''}) = m \int_{s'}^{s''} A_\mu\bigl(x(s)\bigr) r^\mu\, ds,
\end{equation}
integrated along the ``straight line segment" connecting $x'$ and $x''$, parametrized by
\begin{equation}
x^\mu(s) = X^\mu + s r^\mu, \qquad -\frac{1}{2} \leq s \leq \frac{1}{2}.
\end{equation}
As an example, we will consider the case of the rotating frame with the Newton-Cartan spacetime specified by Eq.\eqref{eq:NCrotatingframe}. For this case, the Schwinger phase reads
\begin{equation}
\begin{aligned}
\phi(X,r_X^{x'x''})&=-m\int_{-1/2}^{1/2}ds\,
r^\mu A_\mu(X+sr)\\&={}m\Omega\epsilon_{ijz}r^i\int_{-1/2}^{1/2}(X^j+sr^j)\,ds-\frac{m\Omega^2}{2}r^0\int_{-1/2}^{1/2}
(X_i+s r_i)^2\,ds\\ &=m\Omega\epsilon_{ijz}r^{x'x''}_{X,i}X^j-\frac{m\Omega^2}{2}r_{X,0}^{x'x''}\left( X_i^2+\frac{r_i^2}{12}
\right).   
\end{aligned}
\label{eq:Schwingerphaserotating}
\end{equation}
We have used,
\[
\int_{-1/2}^{1/2}s\,ds=0,
\qquad
\int_{-1/2}^{1/2}s^2\,ds=\frac1{12}.
\]
In the Wigner expansion, retaining only terms linear in the relative separation $r_X^{x'x''}$ (which corresponds to evaluating the gauge field at the midpoint $X$ along the straight-line integration contour), Eq.~\eqref{eq:Schwingerphaserotating} reduces to
\begin{equation}
\phi(X, r_X^{x'x''}) \simeq m\Omega \epsilon_{ijz} r^{x'x''}_{X,i} X^j - \frac{m\Omega^2}{2} r_{X,0}^{x'x''} X_i^2.
\end{equation}
Here, the first term encodes the linear coupling to the Coriolis vector potential induced by the frame rotation at angular velocity $\Omega$, while the second term captures the centrifugal scalar potential contribution. Applying the modified (gauge-covariant) Wigner transformation defined in Eq.~\eqref{eq:WTNC} to the bare inverse Green function in Eq.~\eqref{bareG_R}, these phase contributions shift the canonical momentum and energy to their kinetic counterparts, yielding
\begin{equation}
G^{-1}(X, p_X) = \omega - \frac{p^2}{2m},
\label{eq:GFrotating}
\end{equation}
where we have explicitly decomposed the covector $p_X = (\omega, -\vec{p})$ into the energy $\omega$ and the spatial kinetic momentum $\vec{p}$. Note that Eq.~\eqref{eq:GFrotating} takes the exact same form as the free Schr\"odinger dispersion relation in flat space. In this \emph{gauge-covariant kinetic-momentum} Wigner representation, all explicit rotation-dependent terms cancel leaving the leading-order inverse Green function manifestly independent of the midpoint coordinate $X$.

The derivation of the Boltzmann equation begins by taking the gauge-covariant Wigner transform of the Keldysh equation, Eq.~\eqref{eq:vonNeumann}. This requires evaluating the Wigner transform of a spacetime convolution of two bilocal functions $F_1$ and $F_2$, defined with respect to the invariant NC volume measure as
\begin{equation}
F(x', x'') = (F_1 \circ F_2)(x', x'') = \int dx'''\, \mathfrak{e}_{x'''}\, F_1(x', x''') F_2(x''', x'').
\end{equation}
Here, $\mathfrak{e}_{x'''}$ ensures that the integration over the intermediate spacetime point $x'''$ is manifestly diffeomorphism invariant. In the Wigner representation, this convolution maps onto the Moyal product $F_1(X, p_X) \circ F_2(X, p_X)$, whose gradient expansion systematically generates the drift, force, and geometric terms of the kinetic equation.

With $Y=\zeta(\frac{s'+s'''}{2})$ as the geodesic midpoint between $x'$ and $x'''$ and $y = (s'-s''') u_Y(\frac{s'+s'''}{2})$ as the relative coordinate defined in the tangent space of $Y$, 
we can expand $F(Y,y)$ up to the first gradient correction,
\begin{eqnarray}
F_1(Y,y) =F_1(X,r^{x'x'''}_X) + \frac{1}{2} (r_X^{x'''x''})^\alpha  \frac{D F_1(X,r^{x'x'''}_X) }{D X^\alpha} + \mathcal{O}\left(\frac{D^2}{DX^2}\right).
\end{eqnarray}
The horizontal lift of the derivative in the tangent bundle $\frac{D}{DX^\alpha}$ is required because the relative vector itself changes when the base point is moved. It is defined in terms of the torsionless Milne boost invariant NC connection
\begin{equation}
    \tilde\Gamma^\alpha_{\beta\gamma} = -\hat{v}^\alpha \partial_{(\beta} \tau_{\gamma)} + \frac{1}{2} h^{\alpha\delta} \left( \partial_\beta \bar{h}_{\gamma\delta} + \partial_\gamma \bar{h}_{\beta\delta} - \partial_\delta \bar{h}_{\beta\gamma} \right).
\end{equation}
where
\begin{align}\label{eq:vhat}
\hat{v}^{\mu}
&= v^\mu - h^{\mu\nu}A_\nu ,\notag\\\bar{h}_{\mu\nu}
&= h_{\mu\nu}- \tau_\mu A_\nu- \tau_\nu A_\mu
\end{align}
are the Milne invariant combinations. 
The relation between the midpoints \(X\) and \(Y\) should be understood as a local expansion in a convex normal neighborhood of the NC manifold as follows, 
\begin{equation}\label{COM}
Y^\alpha=X^\alpha+\frac12(r_X^{x'''x''})^\alpha
-\frac18\widetilde\Gamma^\alpha_{\beta\gamma}(X)
(r_X^{x'''x''})^\beta
(r_X^{x'''x''})^\gamma
+O(\Delta s^3).
\end{equation}
where the expansion is considered to subleading order. The relative vector \(y^\alpha\), defined in the tangent space at \(Y\), is obtained by parallel-transporting its representative \((r_X^{x'x'''})^\alpha\), defined at the common midpoint \(X\), from \(X\) to \(Y\).
\begin{eqnarray}\label{rel}
y^\alpha &=&  
(r^{x'x'''}_X)^\alpha - \frac{1}{2}\tilde{\Gamma}^\alpha_{\beta \gamma} (r^{x'x'''}_X)^\beta(r^{x'''x''}_X)^\gamma.
\end{eqnarray}
For both Eq. \eqref{COM} and \eqref{rel}, we have utilized the NC geodesic equation,
\begin{equation}
\frac{d^2 \zeta^\alpha}{d s^2} + \tilde\Gamma^\alpha_{\beta \gamma}  \frac{d \zeta^\beta}{d s} \frac{d \zeta^\gamma}{d s}= 0,
\end{equation}
Note that, the trajectory in the rotating frame already contains the Coriolis and centrifugal accelerations through the connection. As for $F_2$, we define $Z=\zeta(\frac{s'''+s''}{2})$ as the midpoint between $x'''$ and $x''$ and $z = (s'''-s'') u_Z(\frac{s'''+s''}{2})$ is the relative vector in the tangent space of $Z$. The midpoint $Z$ and the relative coordinate $z$ are shifted to the common midpoint $X$ according to
\begin{equation}
Z =  X+\frac{1}{2}r_X^{x'''x'}-\frac18\widetilde\Gamma^\alpha_{\beta\gamma}(X)
(r_X^{x'''x'})^\beta
(r_X^{x'''x'})^\gamma
+O(\Delta s^3), \hspace{0.3cm}
z^\alpha = (r^{x'''x''}_X)^\alpha - {\frac{1}{2}} \tilde{\Gamma}^\alpha_{\beta \gamma} (r^{x'''x''}_X)^\beta(r^{x'''x'}_X)^\gamma.
\end{equation}
Consequently, 
\begin{eqnarray}
F_2(Z,z) = F_2(X,r^{x'''x''}_X) + \frac{1}{2} (r_X^{x'''x'})^\alpha  \frac{D F_2(X,r^{x'''x''}_X) }{D X^\alpha}.
\end{eqnarray}
Substituting $F_1$ and $F_2$ in $F$ yields
is
\begin{equation}
\begin{aligned}
&F(X,p_X)=\int e_X\,dr_X^{x'x''}\int e_X\,dr_X^{x'''X}\,e^{ip_Xr_X^{x'x''}
+i\phi(X,r_X^{x'x''})}\\&\quad\Bigg[
F_1(X,r_X^{x'x'''})F_2(X,r_X^{x'''x''})+\frac{1}{2}(r_X^{x'''x''})^\alpha
\frac{DF_1(X,r_X^{x'x'''})}{DX^\alpha}
F_2(X,r_X^{x'''x''})+\frac{1}{2}
(r_X^{x'''x'})^\alpha
F_1(X,r_X^{x'x'''})
\frac{DF_2(X,r_X^{x'''x''})}{DX^\alpha}
\Bigg]
\\
&\qquad\qquad+\mathcal{O}\left(\frac{D^2}{DX^2}\right).
\end{aligned}
\end{equation}
We introduce local normal coordinates centred at $X$
associated with the torsionless NC connection.
Denoting the tangent vector connecting $X$ to $x'''$
by $u$, the invariant integration measure takes the form
\begin{equation*}
e_{x'''}\,d^{d+1}x'''
=
e_X\left[1+\mathcal{O}(\widetilde{R}u^2)\right]
d^{d+1}u,
\end{equation*}
where $\widetilde{R}$ schematically denotes the curvature
of the NC connection. Since curvature
corrections are beyond the order of the gradient expansion
considered here, we neglect them in the subsequent
analysis. So we make an approximation that $\mathfrak{e}_{x'''} \approx \mathfrak{e}_X$ and interpret $x'''$ as a vector in tangent space of $X$, i.e,  $dx'''\equiv dr^{x'''X}_X$. 
Inverting the Wigner transform and transforming the horizontal derivative we find that 
\begin{eqnarray}
F(X,p_X)
 &\approx& \int \mathfrak{e}_{X}dr^{x'x''}_X e^{ip_Xr^{x'x''}_X+i\phi(X,r_X^{x'x''})} \mathfrak{e}_{X} dr_X^{x'''X} \nonumber \\ && \hspace{2cm} \frac{1}{\mathfrak{e}_{X}} \int \frac{dk_X}{(2\pi)^{d+1}}e^{-ik_X r^{x'x'''}_X-i\phi(X,r_X^{x'x'''})}  \left[ F_1(X,k_X) + \frac{1}{2} (r_X^{x'''x''})^\alpha  \frac{\tilde{D} F_1(X,k_X) }{\tilde{D} X^\alpha}\right] \nonumber \\ && \hspace{2cm} \frac{1}{\mathfrak{e}_{X}}\int \frac{dq_X}{(2\pi)^{d+1}}e^{-iq_Xr^{x'''x''}_X-i\phi(X,r_X^{x'''x''})}\left[ F_2(X,q_X) + \frac{1}{2} (r_X^{x'''x'})^\alpha  \frac{\tilde{D} F_2(X,q_X) }{\tilde{D} X^\alpha}\right].
\end{eqnarray}
Here, we have denoted the Wigner transform of the directional derivative as
\begin{equation}\label{HD:WT}
    \frac{\tilde{D} F_{j}(X,k)}{ \tilde{D}X^\alpha} =   \frac{\partial F_{j}(X,k)}{\partial X^\alpha} + \tilde{\Gamma}^\beta_{\alpha \gamma} k_\beta \frac{\partial F_{j}(X,k)}{\partial k_\gamma}-(\widetilde\nabla_\alpha C_\gamma)
\frac{\partial F_j}{\partial(k_X)_\gamma},
\end{equation}
with
\begin{equation}
C_\mu(X)=-mA_{\mu}(X),\quad \phi(X,r)=C_\mu(X)r^\mu,\qquad \widetilde\nabla_\alpha C_\gamma
=\partial_\alpha C_\gamma
-\widetilde\Gamma^\beta{}_{\alpha\gamma}C_\beta
\end{equation}
In obtaining the above expression, we have performed
an integration by parts with respect to the relative
coordinate and have used the volume compatibility condition
\begin{equation*}
\widetilde{\Gamma}^{\beta}_{\alpha\beta}
=\partial_\alpha\ln \mathfrak{e},
\end{equation*}
which ensures the cancellation of the contributions
arising from the derivative of the invariant volume
measure and the trace of the connection. Next we  define the relative momenta $p^a_X = k_X-p_X$ and $p^b_X = q_X-p_X$, which are deviations of $k_X$ and $q_X$ from the the common momentum $p_X$. It should be noted that as $r^{x'x''}_X =r^{x'x'''}_X+ r^{x'''x''}_X $ and $r_{X}^{x'''X}=\frac{ 1}{2}(-r_{X}^{x'x'''}+r_{X}^{x'''x''})$, the integral measure can be transformed as
$\int dr^{x'x''}_X  {dr_X^{x'''X}} = \int dr^{x'''x'}_X dr_X^{x'''x''} $ with the Jacobian of 1. The contributions from the Schwinger phases evaluated at the common midpoint $X$ cancel owing to the linearity of the phase in the relative coordinate. The remaining
contributions arising from the variation of the gauge
field between the different midpoints are already
incorporated through the covariant derivative of
$C_\mu$ in Eq.~\eqref{HD:WT}. After the integration over momenta and relative-coordinates, we obtain
\begin{equation}\label{eq:moyalprodut}
\begin{aligned}
F(X,p_X)={}&F_1(X,p_X)F_2(X,p_X)-\frac{i}{2}\left(
\frac{\partial F_1(X,p_X)}{\partial X^\alpha}
+\widetilde\Gamma^\beta{}_{\alpha\gamma}(p_X)_\beta
\frac{\partial F_1(X,p_X)}{\partial(p_X)_\gamma}
\right)\frac{\partial F_2(X,p_X)}{\partial(p_X)_\alpha}\\&+\frac{i}{2}
\frac{\partial F_1(X,p_X)}{\partial(p_X)_\alpha}
\left(\frac{\partial F_2(X,p_X)}{\partial X^\alpha}
+\widetilde\Gamma^\beta{}_{\alpha\gamma}(p_X)_\beta
\frac{\partial F_2(X,p_X)}{\partial(p_X)_\gamma}
\right)\\&+\frac{i}{2}
(\widetilde\nabla_\alpha C_\gamma)
\left[\frac{\partial F_1(X,p_X)}{\partial(p_X)_\gamma}
\frac{\partial F_2(X,p_X)}{\partial(p_X)_\alpha}
-\frac{\partial F_1(X,p_X)}{\partial(p_X)_\alpha}
\frac{\partial F_2(X,p_X)}{\partial(p_X)_\gamma}
\right]+O(\partial_X^2).
\end{aligned}
\end{equation}
Since the connection is symmetric in the indices $(\alpha, \gamma)$ while the factor multiplying it is antisymmetric under their exchange, the contraction vanishes identically. Relabeling the dummy indices in the last line Eq. \eqref{eq:moyalprodut} reduces to,
\begin{equation}
 \begin{aligned}
F(X,p_X)
={}&F_1(X,p_X)F_2(X,p_X)-\frac{i}{2}
\frac{\partial F_1(X,p_X)}{\partial X^\alpha}
\frac{\partial F_2(X,p_X)}{\partial(p_X)_\alpha}
+\frac{i}{2}
\frac{\partial F_1(X,p_X)}{\partial(p_X)_\alpha}
\frac{\partial F_2(X,p_X)}{\partial X^\alpha}
\\
&+\frac{i}{2}m\mathcal F_{\alpha\gamma}
\frac{\partial F_1(X,p_X)}{\partial(p_X)_\alpha}
\frac{\partial F_2(X,p_X)}{\partial(p_X)_\gamma}
+O(\partial_X^2).
\end{aligned}   
\end{equation}
where $\mathcal F_{\alpha\gamma}=\partial_{\alpha}A_{\gamma}-\partial_{\gamma}A_{\alpha}$. Finally, this result can be applied to the Keldysh equation to obtain,
\begin{eqnarray}
[G^{-1}_0 \overset{\circ}{,} G^K] =0&\xrightarrow{WT}&  \frac{\partial G_{0}^{-1}(X,p_X) }{(\partial p_X)_\alpha}  \frac{\partial G^K(X,p_X)}{\partial X^\alpha} - \frac{\partial G_{0}^{-1}(X,p_X)}{\partial X^\alpha} \frac{\partial G^K(X,p_X)}{\partial (p_X)_\alpha} \nonumber \\
&& +m\mathcal F_{\alpha\gamma}\frac{\partial G_{0}^{-1}(X,{p_X})}{\partial (p_X)_\alpha}\frac{\partial G^K(X,p_X)}{\partial (p_X)_\gamma}=0.\nonumber\\
\label{eq:BEtorsionless}
\end{eqnarray}
This equation is one of the main results of our paper. It is a modification of the first-order expansion of the Moyal product in curved spacetime and $U(1)$ gauge field \cite{pongsangangan2025}.

For non-interacting fermions in the flat NC spacetime ($A_{\mu}=0$) whose inverse bare Green function is given by Eq.\eqref{eq:bareIGFinflatNC}, the Boltzmann equation Eq.\eqref{eq:BEtorsionless} reduces to
\begin{equation}
    \left(\partial_t+\frac{\vec p}{m}\cdot\partial_{\vec x}\right)
G^K(X,\omega,\vec{p})=0.
\end{equation}
Here we explicitly decompose the four position-vectors $X = (t,\vec{x})$ and four-momentum vector $p_X=(\omega,-\vec{p})$ into time $t$ and spatial coordinates $\vec{x}$ and well as frequency $\omega$ and momentum $\vec{p}$. 

When the spectral function is sharply peaked near the on-shell energy, with a linewidth small compared with the energy scales over which the distribution and transport coefficients vary, we can use the quasiparticle form of the Keldysh Green function \cite{KadanoffBaym1962}, 
\begin{equation}\label{eq:QPA}
 G^K(\vec{x},t;\vec{p},\omega)=2i\Im G^R(X,\omega,\vec{p})(1-2f(\vec{x},t;\omega,\vec{p}))   
\end{equation}
where $f(\vec{x},t;\omega,\vec{p})$ is the semiclassical phase-space distribution function
We assume the system of well-defined quasiparticles of energy dispersion $\epsilon(\vec{p})$ such that the retarded Green's function satisfy
\begin{equation}
\Im G^R(\omega,\vec{p}) = -\pi\delta(\omega-\epsilon(\vec{p})).    
\end{equation}
This put the distribution function on-shell by taking a frequency integration \cite{kamenev2011}.

Subsequently we consider the fermion system observed by the rotating frame of Newton-Cartan spacetime Eq.\eqref{eq:NCrotatingframe}. In this case, the inverse Green function and the Schwinger phase are given above in Eqs.\eqref{eq:Schwingerphaserotating},\eqref{eq:GFrotating}. The Boltzmann equation \eqref{eq:BEtorsionless} becomes

\begin{equation}
\left( \partial_t
+\frac{\vec{p}}{m}\cdot\partial_{\vec{x}}
+\left(-2\vec{\Omega}\times\vec{p}
-m\vec{\Omega}\times
(\vec{\Omega}\times\vec{x})
\right)\cdot\partial_{\vec{p}}
\right)f(\vec{x},t;\omega, \vec{p})=0 
\label{eq:BErotatingframe}
\end{equation}
The rotation gives fictitious electromagnetic forces. Having derived the Boltzmann equation in a torsionless NC background and recovered the Coriolis and centrifugal forces in a rotating frame, we next investigate how the presence of temporal torsion modifies the particle trajectories and the resulting kinetic equation.
 \section{Derivation of Non-relativistic Boltzmann equation in a twistless torsional Newton-Cartan Background}\label{sec4}
 \subsection{Geodesic equation in TTNC background}

As we have discussed so far, in the Keldysh equation, the two factors in each convolution generally have different midpoints. Their relative vectors therefore lie in different tangent spaces. In the torsionless case, we used the geodesic equation to parallel transport both vectors to the common midpoint \(X\). To see how torsion affects this step, we start from the reparametrization-invariant worldline action for a particle of mass \(m\) in a torsional NC background,
\begin{equation}\label{eq:particleaction}
S = -\frac{m}{2} \int_{\gamma} ds~\frac{\bar{h}_{\mu\nu} \dot{\zeta}^\mu \dot{\zeta}^\nu}{\tau_{\rho}\dot{\zeta}^{\rho}}.
\end{equation}
Here $\dot{\zeta}$ denotes the derivative with respect to the parameter $s$. We obtain the Euler-Lagrange equation from the variation of the action with respect to $\zeta^\lambda$ 
\begin{equation}\label{EL}
   \ddot{\zeta}^{\lambda}+  \Gamma^\lambda_{\nu\rho}\dot{\zeta}^\nu \dot{\zeta}^\rho-\frac{\dot{N}}{N}\dot{\zeta}^{\lambda}+\frac{1}{N}h^{\lambda\mu}\partial_{[\mu} \tau_{\rho]} \dot{\zeta}^\rho(\bar{h}_{\alpha\beta}\dot{\zeta}^{\alpha}\dot{\zeta}^{\beta})=0,
\end{equation}
with the short-hand $N \equiv \tau_\rho \dot{\zeta}^\rho$ introduced. In Eq.~\eqref{EL}, the connection is given by,
\begin{equation}\label{TTNCconnection}
    \Gamma^\alpha_{\beta\gamma} = -\hat{v}^\alpha \partial_{\beta} \tau_{\gamma} + \frac{1}{2} h^{\alpha\delta} \left( \partial_\beta \bar{h}_{\gamma\delta} + \partial_\gamma \bar{h}_{\beta\delta} - \partial_\delta \bar{h}_{\beta\gamma} \right).
\end{equation}
We can define the torsion from the antisymmetric combination of the connection,
\begin{equation}
T^{\lambda}_{\mu\nu}=2 \Gamma^\lambda_{[\mu\nu]}=-v^{\lambda}(\partial_{\nu}\tau_{\mu}-\partial_{\mu}\tau_{\nu})    
\end{equation}
The field strength of the clock one-form $\mathcal{T}_{\mu\nu}\equiv (d\tau)_{\mu\nu}
=\partial_\mu\tau_\nu-\partial_\nu\tau_\mu$, is often referred to as ``temporal torsion'' \cite{Jensen:2014aia, Hartong:2022lsy}. For an affine
connection satisfying the metric compatibility condition
$\nabla_\mu\tau_\nu=0$, this two-form corresponds to the temporal projection of the torsion tensor, namely
$\mathcal{T}_{\mu\nu}=\tau_\rho T^\rho{}_{\mu\nu}$.
From a physical perspective, the clock form $\tau_\mu$ acts as a source for the energy current. In particular, within Luttinger's
formulation of thermal transport, a nonvanishing temporal torsion provides a geometric description of a temperature gradient.

Note that in the presence of arbitrary torsion $d\tau\neq 0$, time is not absolute any more. Surprisingly, the absolute nature of time still can be retained for twistless case by imposing the Frobenius condition, \begin{equation}
    \tau\wedge d\tau=\tau_{[\mu}\partial_{\nu}\tau_{\rho]}=0\label{eq:Frob}
\end{equation}
It implies that there exists a foliation by spatial hypersurfaces of constant time dictating that time is globally well-defined locally. This provides a well defined notion of local simultaneity while allowing for spatial variations
in the rate of physical clocks. The reparametrization invariance of the worldline action
allows us to choose an affine parametrization such that
$N=\tau_\rho\dot{\zeta}^\rho$ is a nonvanishing constant.
Choosing the orientation of the worldline parameter such
that $N=-1$, the equation of motion reduces to
\begin{equation}
   \ddot{\zeta}^{\lambda}+  \tilde\Gamma^\lambda_{\nu\rho}\dot{\zeta}^\nu \dot{\zeta}^\rho+h^{\lambda\mu}\partial_{[\mu} \tau_{\rho]} \dot{\zeta}^\rho(\bar{h}_{\alpha\beta}\dot{\zeta}^{\alpha}\dot{\zeta}^{\beta})=0.
   \label{eq:geodesicTNC}
\end{equation}
where $\tilde\Gamma^\lambda_{\nu\rho}$ is the symmetric part of the connection.
In the presence of general temporal torsion, the last
term in Eq.~\eqref{eq:geodesicTNC} introduces a nontrivial dependence on the tangent vector to the worldline. Although this term is homogeneous of degree two in the velocities, it cannot, in general, be expressed in terms of a velocity-independent affine connection.

This complicates the direct application of the geometric
construction employed in the previous sections. A
particularly useful simplification arises when the
temporal one-form satisfies the twistless condition \eqref{eq:Frob}. In this case, the
temporal torsion can be expressed in terms of the acceleration one-form $a_\mu$ as \cite{Hartong:2022lsy} \footnote{TTNC geometry can also be obtained by gauging the Schr\"odinger algebra~\cite{Bergshoeff:2014uea}. This construction extends the standard gauging of the Bargmann algebra by incorporating dilatations and special conformal transformations. Within this framework, the twistless condition takes the form of a constraint
relating the exterior derivative of the clock one-form to the
dilatation gauge field.},
\begin{equation}\label{eq:twistmaintext}
    \partial_{\mu}\tau_{\nu}-\partial_{\nu}\tau_{\mu}=a_\mu \tau_\nu - a_\nu \tau_\mu,
\end{equation}
Using the orthogonality condition
$h^{\lambda\mu}\tau_\mu=0$, we obtain
\begin{equation}
\begin{aligned}
h^{\lambda\mu}\partial_{[\mu}\tau_{\rho]}
\dot{\zeta}^{\rho}
=\frac12 h^{\lambda\mu}
\left(a_\mu\tau_\rho-a_\rho\tau_\mu\right)
\dot{\zeta}^{\rho}=\frac{N}{2}h^{\lambda\mu}a_\mu.
\end{aligned}
\end{equation}
Substituting this expression into Eq.~\eqref{eq:geodesicTNC}, the geodesic
equation reduces to,
\begin{equation}
\ddot\zeta^\mu+
\left[\widetilde\Gamma^\mu{}_{(\nu\rho)}
+\frac12 h^{\mu\sigma}a_\sigma\bar h_{\nu\rho}
\right]\dot\zeta^\nu\dot\zeta^\rho=0.
\end{equation}
 with the acceleration given by 
\begin{equation}
a_{\mu}=v^{\nu}(\partial_{\nu}\tau_{\mu}-\partial_{\mu}\tau_{\nu}).
\end{equation}
satisfying $v^{\mu}a_{\mu}=0$. It should be emphasized that the geodesic equation in TTNC background has the same structure as the torsionless NC and relativistic curved spacetime. 

\subsection{Boltzmann equation in twistless torsional NC background}
With the geodesic equation above, the derivation of the Boltzmann equation in TTNC background from the Keldysh equation goes through essentially unchanged. The only modification is to replace the torsionless NC connection with \(
(\Gamma^\beta{}_{\alpha\gamma}){}_{\mathrm{eff}}
=
\widetilde\Gamma^\beta{}_{(\alpha\gamma)}
+\frac12 h^{\beta\sigma}a_\sigma\bar h_{\alpha\gamma}.
\) Before proceeding with the Wigner transformation, we
observe that the effective connection is symmetric in
its lower indices and preserves the invariant volume
measure. In particular, using the twistless condition, we obtain (For details see Appendix \ref{app:volume_preservation_TTNC})
\begin{equation}\label{invvolume}
\begin{aligned}
(\Gamma_{\alpha\beta}^{\beta}){}_{\mathrm{eff}}
&=\widetilde{\Gamma}^{\beta}_{(\alpha\beta)}
+\frac12 h^{\beta\sigma}a_\sigma
\bar h_{\alpha\beta}\\
&=\partial_\alpha\ln \mathfrak{e}.
\end{aligned}
\end{equation}
Consequently, the cancellation of the volume-dependent
contributions in the Wigner transformation continues
to hold for the effective connection. Since the effective connection is symmetric in its
lower indices, the explicit connection dependent
contributions to the first-order gradient expansion
cancel upon antisymmetrization of the Moyal product.
The resulting kinetic equation retains
the same functional form as Eq.~\eqref{eq:BEtorsionless},
\begin{eqnarray}\label{BETTNC}
[G^{-1}_0 \overset{\circ}{,} G^K] =0&\xrightarrow{WT}& \frac{\partial G^{-1}(X,p_X)}{\partial(p_X)_\alpha}
\frac{\partial G^{K}(X,p_X)}{\partial X^\alpha}
-\frac{\partial G^{-1}(X,p_X)}{\partial X^\alpha}
\frac{\partial G^{K}(X,p_X)}{\partial(p_X)_\alpha}
+
m\mathcal F_{\alpha\gamma}
\frac{\partial G^{-1}(X,p_X)}{\partial(p_X)_\alpha}
\frac{\partial G^{K}(X,p_X)}{\partial(p_X)_\gamma}=0 .\nonumber\\
\end{eqnarray}
The effects of temporal torsion enter through the
spacetime dependence of the NC background
fields appearing in the inverse Green function and,
where applicable, through the field strength of the
Bargmann gauge field.
However, $G^{-1}(X,p_X)$ is different due to the presence of temporal torsion, in contrast to Eq.~\eqref{eq:GFrotating} in the preceding section. 
Next section, we argue that a temperature gradient exposed to non-relativistic fermions generates a fictitious torsion for a Newton-Cartan spacetime. As an illustration, we will use the above equation to study thermal transport of non-relativistic electrons.

\section{Thermal Transport and Boltzmann equation in a torsional NC Background} \label{sec5}
\begin{figure}[t]
\includegraphics[width=0.4\textwidth]{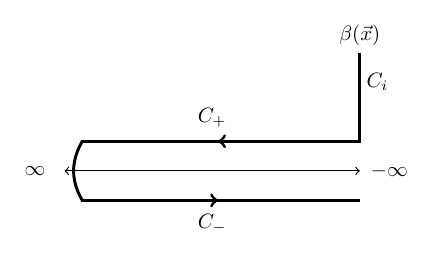}
		\caption{Keldysh contour}
		\label{fig:keldyshcontour}
\end{figure}

\subsection{Temperature gradient as a temporal torsion}
We formulate the real-time dynamics on a closed Keldysh contour as depicted in Fig.\ref{fig:keldyshcontour}. To describe a system with a spatially varying temperature, we
assume that the temperature profile varies sufficiently slowly
over microscopic length scales such that a local equilibrium
description is applicable. The initial state of the system can
then be specified by the local Gibbs density matrix
\begin{equation}
    \hat{\rho}_{\mathrm{loc}}
    = \frac{1}{Z_{\mathrm{loc}}}
    \exp\left[
    -\int d^d x\,\beta(\vec{x})
    \hat{\mathcal{H}}(\vec{x})
    \right],
\end{equation}
where $\hat{\mathcal{H}}(\vec{x})$ and $\hat{n}(\vec{x})$
denote the Hamiltonian density and the particle number density,
respectively, $\epsilon_c$ is the spatially uniform chemical
potential, and $\beta(\vec{x})=1/T(\vec{x})$ is the local
inverse temperature. The normalization factor $Z_{\mathrm{loc}}$
is determined by the condition
$\mathrm{Tr}\,\hat{\rho}_{\mathrm{loc}}=1$.

Following Luttinger's prescription, we introduce a fictitious
gravitational potential $\psi(\mathbf{x})$ through
\begin{equation}
    \beta(\vec{x})=\beta_0 e^{\psi(\vec{x})},
\end{equation}
where $\beta_0=1/T_0$ denotes a spatially uniform reference
inverse temperature. The local Gibbs density matrix can
therefore be rewritten as
\begin{equation}
    \hat{\rho}_{\mathrm{loc}}
    =\frac{1}{Z_{\mathrm{loc}}}
    \exp\left[
    -\beta_0\int d^d x\,e^{\psi(\vec{x})}
    \hat{\mathcal{H}}(\vec{x})
    \right].
\end{equation}
Thus, the spatial inhomogeneity of the temperature can be
encoded in a position-dependent coupling to the energy density,
while keeping the length of the imaginary-time branch of
the Keldysh contour fixed at $\beta_0$.

Within the Newton--Cartan framework, this coupling admits a
natural geometric interpretation in terms of a spatially
varying clock one-form, with the spatial metric remaining
flat. In particular, we choose
\begin{equation}\label{Luttinger}
    \tau_\mu=-e^{\psi(\vec{x})}\delta_\mu^0,\quad v^\mu = e^{-\psi(\vec{x})}\delta^\mu_0, 
    \qquad
    h^{\mu\nu}=\delta_i^\mu\delta_j^\nu\delta^{ij}.
\end{equation}
The condition for thermal equilibrium in the presence of
the Luttinger potential is then given by
\begin{equation}
    T(\vec{x})e^{\psi(\vec{x})}=T_0.
\end{equation}
Taking a spatial derivative of the above expression, we
obtain the Luttinger relation
\begin{equation}
    \label{eq:Luttinger_relation}
    \partial_i\psi(\vec{x})
    =-\frac{\partial_iT(\vec{x})}{T(\vec{x})}
    \simeq-\frac{\partial_iT(\vec{x})}{T_0},
\end{equation}
where the last equality holds to linear order in the
temperature variation about $T_0$. We emphasize that this
relation expresses the condition of thermal equilibrium,
wherein the effect of the temperature gradient is precisely
compensated by that of the fictitious gravitational potential.
As discussed previously in Ref. \cite{GromovAbanov2015}, this choice of the clock form is not closed and therefore gives rise to the non-zero temporal torsion formally defined as
\begin{equation}
\mathcal{T}_{\mu \nu} = \partial_\mu \tau_\nu - \partial_\nu \tau_\mu.
\end{equation}
By utilizing Eq.~\eqref{Luttinger}, to linear order in $\psi$, the temporal torsion can be generated by a temperature gradient as
\begin{equation}
\mathcal{T}_{0i} = -\mathcal{T}_{i0} \simeq -\frac{\partial_{i}T}{T_0}
\end{equation}
From the twistless condition \eqref{eq:twistmaintext}, we can now identify the acceleration with the gradient of Luttinger potential
\begin{equation}
    a_i=\partial_i\psi
\end{equation}
It should be noted that while Newtonian gravity perturb both time and spatial components of the metric, the temperature gradient only introduces perturbation to the time component.

\subsection{Boltzmann equation in Luttinger potential}
We consider the non-interacting theory of fermions with the action Eq.\eqref{eq:fermionaction} in the Luttinger potential specified by the Newton-Cartan structure given in Eq.~\eqref{Luttinger}. We add the chemical potential $\epsilon_c$ of the many-body system via the introduction of gauge field $mA_\mu = -\epsilon_c \tau_\mu$. Here we have not considered the rotating frame yet. The Wigner transform of inverse Green function $G^{-1}$ is given by Eq.\eqref{eq:inverseGreenfunction} according to,
\begin{eqnarray}\label{eq:GI}
G^{-1}=e^{-\psi}\omega-\epsilon({\vec p})\qquad \epsilon({\vec p})=\frac{p^2}{2m}
\end{eqnarray}
With the Fourier covector \((p_X)_\alpha=(\omega,-\mathbf p)\) we have the following derivatives,
\begin{equation}\label{eq:GK}
\frac{\partial G^{-1}}{\partial(p_X)_0}=e^{-\psi}, \qquad \frac{\partial G^{-1}}{\partial(p_X)_i}=\frac{p_i}{m},
\qquad
\partial_i G^{-1}=-e^{-\psi}\omega\,\partial_i\psi.    
\end{equation}
Substituting Eq.~\eqref{eq:GK} in Eq.~\eqref{BETTNC} we obtain,
\begin{equation}
\Big(e^{-\psi}\partial_t+ \frac{\vec{p}}{m} \cdot \partial_{\vec{x}}-(e^{-\psi}\omega-\epsilon_c)\partial_{\vec{x}}\psi\cdot\partial_{\vec{p}}+\epsilon_ce^{\psi}\frac{\vec{p}}{m}\cdot\partial_{\vec{x}}\psi \partial_{\omega}\Big)G^K=0
\end{equation}
Substituting the retarded Green's function in the static background  \footnote{Using the identity $\Im(y+i0^+)^{-1}=-\pi\delta(y)$ we obtain $\Im G^R(X,\omega,\vec{p})=-\pi\delta(e^{-\psi(\mathbf x)}\omega-\epsilon(\vec{p})))$ }, 
\begin{equation}
G^R(\vec{x},t,\omega,\vec p)
=(e^{-\psi(\vec x)}\omega-\epsilon(\vec{p})+i0^+)^{-1}    
\end{equation}
in \eqref{eq:QPA}, we put the distribution function on-shell by taking a frequency integration. We finally obtain the Boltzmann equation in the presence of the temporal torsion,
\begin{equation}
\left(\left(1-\mathcal{O}(\psi)\right)\partial_t + \frac{\vec{p}}{m} \cdot \partial_{\vec{x}} - (\epsilon(\vec{p})-\epsilon_c){\partial_{\vec{x}}\psi}\cdot\partial_{\vec{p}}\right) f(\vec{x},t,\vec{p}) = 0.
\end{equation}
Thermal correction of the dispersion relation, the coefficient of $\partial_t$ of order $\mathcal{O}(\psi)$, is neglected. The temperature gradient associated with the temporal torsion comes from
\begin{equation}
\frac{\partial h^{\mu\nu}}{\partial X^{\alpha}} = 0 \hspace{0.1cm}\mathrm{and} \hspace{0.1cm}
\frac{\partial v^\mu}{\partial X^{\alpha}}=-\delta^{\mu}_0\delta_i^{\alpha}\partial_{i}\psi + \mathcal{O}(\psi\partial_{\vec{x}}\psi) \approx \delta^{\mu}_0\delta_i^{\alpha} \frac{\partial_{i}T}{T_0}.
\end{equation}
At this stage, it is important to distinguish between the
role of the Luttinger potential in establishing thermal
equilibrium and its role in driving thermal transport.
To illustrate this distinction, we consider the local equilibrium Fermi-Dirac distribution
\begin{equation}
    f^0(x, p)=\frac{1}{e^{(\epsilon(\mathbf{p})-\epsilon_c)/T(\mathbf{x})}+1}
\end{equation}
For a spatially uniform chemical potential, the action of
the collisionless Boltzmann operator on the above distribution
gives, to linear order in the temperature variation and the
Luttinger potential,
\begin{equation}
\begin{aligned}
    \left[
    \frac{\vec{p}}{m}\cdot\partial_{\vec{x}}
    -(\epsilon(\vec{p})-\epsilon_c)
    \partial_{\vec{x}}\psi\cdot\partial_{\vec{p}}
    \right]f^0
     =
    -(\epsilon(\vec{p})-\epsilon_c)
    \frac{\partial f^0}{\partial\epsilon}
    \frac{\vec{p}}{m}\cdot
    \left(
    \frac{\partial_{\vec{x}}T}{T_0}
    +\partial_{\vec{x}}\psi
    \right).
\end{aligned}
\end{equation}
It follows immediately that the equilibrium condition
\begin{equation}
   \partial_{\vec{x}}\psi
    =-\frac{\partial_{\vec{x}}T}{T_0}
\end{equation}
ensures an exact cancellation between the contributions
arising from the temperature gradient and the fictitious
gravitational potential.

For the calculation of thermal transport, however, we
employ the Luttinger potential as an external mechanical
perturbation that reproduces the response of the system
to an imposed temperature gradient. To this end, we
consider a spatially uniform equilibrium distribution at
temperature $T_0$ and identify
\begin{equation}
    \partial_{\vec{x}}\psi
    =\frac{\partial_{\vec{x}}T}{T_0}.
\end{equation}
With this identification, the mechanical force induced by
the Luttinger potential generates precisely the same
driving term in the linearized Boltzmann equation as that
arising from the spatial dependence of the local equilibrium
distribution in the absence of the Luttinger potential.
These two equivalent descriptions of the thermal drive
must be employed separately, since including both
simultaneously would amount to double counting the
effect of the temperature gradient. In what follows,
we adopt the mechanical description of thermal transport.

We now consider the fermionic system in a uniformly rotating
reference frame with angular velocity ${\Omega}$.
The corresponding gauge potential is given by
\begin{equation}
    mA_\mu=-\epsilon_c\tau_\mu
    -m\delta_\mu^i\Omega\epsilon_{ijz}x^j
    -\frac{m}{2}\tau_\mu\Omega^2 x_i^2.
\end{equation}
In addition, we introduce a harmonic confining potential
\begin{equation}
    A_\mu^{\mathrm{conf}}
    =\frac{1}{2}\tau_\mu\Omega^2 x_i^2,
\end{equation}
whose strength is tuned such that the resulting restoring
force exactly compensates the centrifugal force. In this
limit, the Coriolis force remains the sole dynamical
contribution arising from rotation. We emphasize that
exact centrifugal compensation also eliminates the net
radial restoring force. Global confinement of the fermionic
gas therefore requires either suitable spatial boundaries
or a residual trapping potential. In the following, we
restrict our attention to the bulk of the system, where
boundary effects and spatial variations of the residual
trapping potential can be neglected. Under these
assumptions, the Boltzmann equation reduces to
\begin{equation}
\left(\partial_t + \frac{\vec{p}
}{m} \cdot \partial_{\vec{x}} +\Bigg( 2\vec{p}\times\vec{\Omega}- (\epsilon(\vec{p})-\epsilon_c) \frac{\partial_{\vec{x}}T}{T_0}\Bigg)\cdot\partial_{\vec{p}}\right) f(\vec{x},t,\vec{p})=0.
\end{equation}
In addition to the force induced by the temperature gradient, rotation gives rise to the Coriolis force.
\subsection{Self-energies from electron-impurity interaction}
\begin{figure}[h!]
		\includegraphics[width=0.2\textwidth]{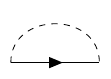}
		\caption{Feynman diagram representing self-energy from electron-impurity interaction within the Born approximation.}
		\label{fig:selfenergy}
\end{figure}

So far, we have derived the kinetic equations for the non-interacting systems. They give diverging longitudinal conductivity since there are no relaxation channels available. In this section, we include the electron-impurity interaction to relax heat current and, consequently, obtain the finite thermal conductivity. We model the impurities by a static scalar potential energy $V_{\rm dis}(\vec x)$ coupled to the fermion number density
$\bar\psi\psi$. The disorder action on the Keldysh contour $\mathcal C$
is
\begin{equation*}
S_{\rm dis}
=
-\int_{\mathcal C}dt\int d^d x\,\mathfrak{e}(x)\,
V_{\rm dis}(\vec x)\,\bar\psi(x)\psi(x),
\end{equation*}
The impurity potential can be thought of as a spatial fluctuation of the chemical potential. We assume \emph{static} random impurity potential with white-noise correlator and zero mean on the flat spatial slices
\begin{equation}
\langle V_{\mathrm{dis}}(\vec{x})\rangle=0 \hspace{0.2cm}\hspace{0.3cm} \langle V_{\mathrm{dis}}(\vec{x})V_{\mathrm{dis}}(\vec{x}')\rangle = \gamma^2\delta^{(d)}(\vec{x}-\vec{x}').
\end{equation}
The effect of electron-impurity interaction is taken into account perturbatively. To the second order in $V_{\mathrm{dis}}$, the Born self-energy is given by
\begin{equation}
\Sigma^{a}(x',x'')=\gamma^2 \delta(\vec{x}'-\vec{x}'')G^{a}_0(x',x'') \qquad a\in\{R,A,K\}.
\end{equation}
where \(G_0^a\) is the disorder-free Green function in the prescribed Newton-Cartan background. Fig. \ref{fig:selfenergy} shows the Feynman diagram of this self-energy. The solid line represents fermionic  Green function and the dashed line represents correlation function of the impurity potential. In the Keldysh formalism, the self-energy consists of three components, i.e, retarded (R), advanced (A), and Keldysh (K) components.
Subtracting the right Dyson equation from the left Dyson equation for the Keldysh component yields
\begin{equation}\label{eq:Dyson}
[G_0^{-1}\overset{\circ}{,} ~G^K](x',x'') = (\Sigma^R \circ G^K + \Sigma^K\circ G^A-G^R\circ\Sigma^K-G^K\circ\Sigma^A)(x',x'') .
\end{equation}
where \([A\overset{\circ}{,}B]=A\circ B-B\circ A\), and \(\circ\) denotes convolution with the Newton–Cartan volume measure,
\begin{equation}
(A\circ B)(x',x'')
=\int d^{d+1}y\,\mathfrak{e}(y)\,A(x',y)B(y,x'').    
\end{equation}
We now perform the Wigner transformation of both sides of the Keldysh equation. While the leading nonvanishing contribution to the commutator on the left hand side arises
at first order in the gradient expansion, we retain only the zeroth order contribution to the Moyal products on the
right hand side. Within this approximation, the collision
term in Wigner space takes the form
$(\Sigma^R-\Sigma^A)G^K+\Sigma^K(G^A-G^R)$, where all the Green functions and self-energies are
evaluated at the same phase-space coordinates
$(X,\omega,\vec{p})$. Introducing the spectral function
\begin{equation}
    \mathcal{A}(X,\omega,\vec{p})
    =i(G^R-G^A)
    =-2\,\mathrm{Im}\,G^R,
\end{equation}
we express the Keldysh Green function in terms of the semiclassical distribution function as given in \eqref{eq:QPA}. Since the impurity potential is static, the scattering
process conserves frequency. Consequently, within the
Born approximation, the Wigner-transformed self-energies
are given by
\begin{equation}
    \Sigma^a(X,\omega,\vec{p})
    =\gamma^2\int\frac{d\vec{k}}{(2\pi)^d}
    G_0^a(X,\omega,\vec{k}),
    \qquad a\in\{R,A,K\}.
\end{equation}
Substituting these expressions into the collision term
and retaining contributions to leading order in the
disorder strength, we arrive at the collision integral
for elastic electron--impurity scattering,
\begin{equation}
\label{eq:impurity_collision_integral}
\begin{aligned}
    I_{\mathrm{coll}}[f](\vec{x},t,\vec{p})
   = -2\pi\gamma^2\int \frac{d\vec{k}}{(2\pi)^{d}} \delta(\epsilon(\vec{p})-\epsilon(\vec{k})) \left( f(\vec{x},t,\vec{p}) - f(\vec{x},t,\vec{k})\right)
\end{aligned}
\end{equation}
Here we assumed that in the quasiparticle approximation, the spectral function
is sharply peaked around the on-shell energy and is given by
\begin{equation}
    \mathcal{A}(X,\omega,\vec{p})
    =2\pi\delta\left(
    e^{-\psi(\vec{x})}\omega-\epsilon(\vec{p})
    \right).
\end{equation}
The energy-conserving delta function reflects the elastic
nature of scattering from static impurities. Throughout
this derivation, we have neglected gradient corrections
to the collision integral arising from higher-order terms
in the Moyal expansion, as well as the disorder-induced
renormalization of the quasiparticle dispersion \cite{kamenev2011}.

\subsection{Thermal transport}
Having derived the kinetic equation for the disordered electron gas in a rotating reference frame in the presence of a temporal torsion realized as the temperature gradient $\partial_jT$, we now aim to solve the equation for thermal conductivity $\kappa_{ij}$. It is defined via Fourier's law as follows,
\begin{equation}\label{eq:HT}
q_{i} = -\kappa_{ij}\partial_{j}T.
\end{equation}
where $q_i$ is the heat current in the $i$-direction given by,
\begin{equation}
q_i = g_s\int \frac{d\vec{p}} {(2\pi)^d} (\epsilon(p)-\epsilon_c) \frac{p_i}{m} f(\vec{p})    
\end{equation}
Here $g_s$ denotes the spin degeneracy, $\epsilon(p)$ is assumed to follow a quadratic dispersion relation, and $\epsilon_c$ is the chemical potential (or reference energy). Although the solution method is standard and known in the literature (see, e.g., Ref.~\cite{Nakagawa1956}), we present the explicit derivation for a two-dimensional rotating electron gas trapped in a confining potential on the TTNC background. We work in the centrifugal limit, in which the centrifugal force is exactly balanced by the confining potential, leaving the Coriolis force as the sole dynamical effect of rotation. Restricting our attention to steady-state and spatially homogeneous solutions, the Boltzmann equation reduces to
\begin{equation}\label{eq:BE}
\Bigg( 2\vec{p}\times\vec{\Omega}-(\epsilon(\vec{p})-\epsilon_c) \frac{\partial_{\vec{x}}T}{T_0}\Bigg)\cdot\partial_{\vec{p}} f(\vec{p}) = 2\pi\gamma^2\int \frac{d\vec{k}}{(2\pi)^{d}} \delta(\epsilon(\vec{p})-\epsilon(\vec{k})) \left( f(\vec{k}) - f(\vec{p})\right).
\end{equation}
This equation can be solved within the linear-response regime by the ansatz
\begin{equation}\label{ansatz}
f(\vec{p}) = f^0(\vec{p})+\delta f(\vec{p})    
\end{equation}
where $f^{0}(\vec{p})$ is given by the Fermi-Dirac distribution function,
\begin{equation}
f^{0}(\vec{p}) = (1+e^{(\epsilon(\vec{p})-\epsilon_c)/T_0})^{-1}  
\end{equation}
and the perturbation to linear order in the temperature gradient is
\begin{equation}\label{eq:df}
\begin{aligned}
\delta f(\vec{p}) &=(\epsilon(\vec{p})-\epsilon_c)\Big( \tau_\parallel  \frac{\partial_{\vec{x}}T}{T_0} \cdot\partial_{\vec p}f^0(\vec{p}) + \tau_{\perp} \left( \frac{\partial_{\vec{x}}T }{T_0}\times\vec{\Omega} \right) \cdot\partial_{\vec p} f^0(\vec{p})\Big) \\&= (\epsilon(\vec{p})-\epsilon_c)\Big( \tau_\parallel  \frac{\partial_{\vec{x}}T}{mT_0} \cdot\vec{p} + \tau_{\perp} \left( \frac{\partial_{\vec{x}}T }{mT_0}\times\vec{\Omega} \right) \cdot\vec{p}\Big) \frac{\partial f^0(\vec{p})}{\partial\epsilon}
\end{aligned}
\end{equation}
Here, \(\tau_\parallel\) and \(\tau_\perp\) are coefficients characterizing the longitudinal and transverse responses to the applied temperature gradient, respectively. Substituting \eqref{ansatz}, the l.h.s of Eq. \eqref{eq:BE} up to linear order in the temperature gradient boils down to, 
\begin{equation}\label{eq:BE1}
\begin{aligned}
&\Big( 2\vec{p}\times\vec{\Omega}\Big)\cdot\partial_{\vec{p}} \delta f(\vec{p})- (\epsilon(\vec{p})-\epsilon_c) \frac{\partial_{\vec{x}}T}{T_0}\cdot\partial_{\vec{p}} f^0(\vec{p}) \\&\qquad= \frac{2(\epsilon(\vec{p})-\epsilon_c)}{mT_0}
\frac{\partial f^0(\vec{p})}{\partial\epsilon}
\Big[
\Omega^2\tau_\perp\,\vec p\cdot \partial_{\vec{x}}T
-\tau_\parallel
\vec p\cdot(\partial_{\vec{x}}T\times\vec\Omega)
-  \frac{1}{2}\vec{p}\cdot\partial_{\vec{x}}T\Big]
\end{aligned}
\end{equation}
where for the two-dimensional geometry, we have used
\[
(\vec p\times\vec\Omega)\cdot\partial_{\vec{x}}T
=-\vec p\cdot(\partial_{\vec{x}}T\times\vec\Omega),\quad (\vec p\times\vec\Omega)
\cdot(\partial_{\vec{x}}T\times\vec\Omega)
=\Omega^2\vec p\cdot\partial_{\vec{x}}T,
\]
Subsequently, we consider the r.h.s of Eq.~\eqref{eq:BE}. For isotropic white-noise disorder, it simplifies to,
\begin{equation}
\begin{aligned}
I_{\rm coll}
={}&2\pi\gamma^2
\int\frac{d^2k}{(2\pi)^2}
\delta(\epsilon_{\vec p}-\epsilon_{\vec k})
[\delta f(\vec k)-\delta f(\vec p)].
\end{aligned}    
\end{equation}
The first term vanishes by angular integration because \(\delta f(\vec k)\) is odd in \(\vec k\). Therefore, it gives,
\begin{equation}\label{col}
 I_{\rm coll}=-\Gamma\delta f(\vec p),\quad \text{with}\quad \Gamma=2\pi\gamma^2
\int\frac{d^2k}{(2\pi)^2}
\delta(\epsilon_{\vec p}-\epsilon_{\vec k})
=m\gamma^2. 
\end{equation}
Here we have used the two-dimensional parabolic dispersion and the density of states per spin. Substituting Eqs. \eqref{eq:BE1} and \eqref{col} into the linearized Boltzmann equation and equating the coefficients of the two independent angular structures $\vec p\cdot\partial_{\vec{x}}T$ and $\vec p\cdot(\partial_{\vec{x}}T\times\vec\Omega)$ respectively on both sides of Eq. \eqref{eq:BE} we obtain the following set of coupled algebraic equations,
\begin{equation}
\begin{aligned}
\Gamma\tau_\parallel
+2\Omega^2\tau_\perp&=1,\\
-2\tau_\parallel+\Gamma\tau_\perp&=0.
\end{aligned}
\end{equation}
Consequently, we find the solution of the Boltzmann equation given by
\begin{equation}
\begin{pmatrix}
\tau_\parallel\\[2pt]
\tau_\perp\end{pmatrix}
=\frac{1}{\Gamma^2+4\Omega^2}
\begin{pmatrix}
\Gamma&-2\Omega^2\\
2&\Gamma
\end{pmatrix}
\begin{pmatrix}
1\\
0
\end{pmatrix}
=
\frac{1}{\Gamma^2+4\Omega^2}
\begin{pmatrix}
\Gamma\\
2
\end{pmatrix}.    
\end{equation}
Equivalently, in terms of the impurity relaxation time \(\tau=\Gamma^{-1}\),
\begin{equation}\label{tau}
\tau_\parallel=\frac{\tau}{1+4\Omega^2\tau^2},
\qquad \tau_\perp =\frac{2\tau^2}{1+4\Omega^2\tau^2}.    
\end{equation}
We assume that in Eq.~\eqref{eq:HT}, the temperature gradient is imposed along the $1$-direction, i.e., $\partial_1 T$. Since the equilibrium distribution is an even function of momentum, its contribution to the heat current vanishes upon momentum integration,
\begin{equation}
    \int\frac{d^2p}{(2\pi)^2}
    (\epsilon(\vec{p})-\epsilon_c) \frac{p_i}{m}f^0(\vec{p})=0.
\end{equation}
For an isotropic two-dimensional system, the thermal conductivity tensor admits the decomposition
\begin{equation}
\kappa_{ij}=\kappa_L\delta_{ij}+\kappa_H\varepsilon_{ij},\qquad \varepsilon_{12}=+1,
\label{eq:kappa_tensor_decomposition}
\end{equation}
where $\kappa_L$ and $\kappa_H$ denote the longitudinal and Hall components, respectively. In the following we will thus compute,
\begin{equation}
\kappa_{11}=\kappa_{22}=\kappa_L,\qquad \kappa_{12}=-\kappa_{21}=\kappa_H.
\end{equation}
\paragraph{Longitudinal conductivity:} The longitudinal heat current is therefore entirely determined by the nonequilibrium correction,
\begin{equation}
\begin{aligned}
q_1&=g_s\int\frac{d^2p}{(2\pi)^2}(\epsilon(\vec{p})-\epsilon_c) \frac{p_1}{m}\delta f(\vec{p})\\&={}\frac{g_s\partial_1T}{m^2T_0}\int\frac{d^2p}{(2\pi)^2}
(\epsilon(\vec{p})-\epsilon_c)^2\frac{\partial f^0}{\partial\epsilon}    \left(\tau_\parallel p_1^2-\Omega\tau_\perp p_1p_2\right).
\end{aligned}
\end{equation}
The mixed contribution proportional to $p_1p_2$
vanishes due to the rotational invariance of the equilibrium distribution. Comparing with $q_1=-\kappa_{11}\partial_1T$, we obtain the longitudinal thermal conductivity,
\begin{equation}
\kappa_{11} =\frac{g_s\tau_\parallel}{m^2T_0}    \int\frac{d^2p}{(2\pi)^2}(\epsilon(\vec{p})-\epsilon_c)^2p_1^2
\left(-\frac{\partial f^0}{\partial\epsilon}\right).
\label{eq:kappa11_momentum}
\end{equation}
To evaluate the momentum integral explicitly, we introduce polar coordinates in momentum space,
\begin{equation}
    p_1=p\cos\theta,\qquad
    p_2=p\sin\theta,\qquad
    d^2p=p\,dp\,d\theta.
\end{equation}
Angular integration yields,
\begin{equation}
    \kappa_{11}=\frac{g_s\tau_\parallel}{4\pi m^2T_0}
    \int_0^\infty dp\,p^3(\epsilon(\vec{p})-\epsilon_c)^2
    \left(-\frac{\partial f^0}{\partial\epsilon}\right).
\end{equation}
Furthermore, utilizing the quadratic dispersion relation we can change the integration variable from momentum to energy, to obtain
\begin{equation}
 \kappa_{11}= \frac{g_s\tau_\parallel}{2\pi T_0} \int_0^\infty d\epsilon\,\epsilon(\epsilon-\epsilon_c)^2
    \left(-\frac{\partial f^0}{\partial\epsilon}\right).
 \label{eq:kappa11_energy}
\end{equation}
We can replace $\frac{\partial f^0}{\partial\epsilon}=-\frac{1}{T_0}f^0(1-f^0)$ for further manipulation.\vspace{1em}
\paragraph{Thermal Hall conductivity:} The Coriolis force deflects the motion of quasiparticles in the direction transverse to the applied temperature gradient, thereby generating a transverse heat current. The corresponding heat current is given by
\begin{equation}
q_2=g_s\int\frac{d^2p}{(2\pi)^2}(\epsilon(\vec{p})-\epsilon_c)\frac{p_2}{m}\delta f(\vec{p}).
\end{equation}
Substituting Eq.~\eqref{eq:df}, we obtain
\begin{equation}
\begin{aligned}
q_2={}&\frac{g_s\partial_1T}{m^2T_0}\int\frac{d^2p}{(2\pi)^2}
(\epsilon(\vec{p})-\epsilon_c)^2\frac{\partial f^0}{\partial\epsilon}\left(
\tau_\parallel p_1p_2 -\Omega\tau_\perp p_2^2\right)\\={}&
-\frac{g_s\Omega\tau_\perp\partial_1T}{m^2T_0}  \int\frac{d^2p}{(2\pi)^2}(\epsilon(\vec{p})-\epsilon_c)^2p_2^2 \frac{\partial f^0}{\partial\epsilon}.
\end{aligned}
\label{eq:transverse_heat_current}
\end{equation}
where the $p_1p_2$ term vanishes similarly to the longitudinal case. Comparing with $q_2=-\kappa_{21}\partial_1T$, we obtain the thermal Hall conductivity
\begin{equation}
\kappa_{21}=\frac{g_s\Omega\tau_\perp}{m^2T_0} \int\frac{d^2p}{(2\pi)^2}(\epsilon(\vec{p})-\epsilon_c)^2p_2^2
\left(\frac{\partial f^0}{\partial\epsilon}\right).
\label{eq:kappa21_momentum}
\end{equation}
Expressing the momentum integral in polar coordinates, carrying out the angular integration and changing the integration variable from $p$ to $\epsilon$, we
obtain
\begin{equation}
\kappa_{21}=\frac{g_s\Omega\tau_\perp}{2\pi T_0}   \int_0^\infty d\epsilon\,\epsilon(\epsilon-\epsilon_c)^2
\left(\frac{\partial f^0}{\partial\epsilon}\right).
\label{eq:kappa21_energy}
\end{equation}
Both components of the thermal conductivity tensor involve the
same energy integral,
\begin{equation}
    \mathcal{I}(T_0,\epsilon_c)
    \equiv
    \int_0^\infty d\epsilon\,
    \epsilon(\epsilon-\epsilon_c)^2
    \left(-\frac{\partial f^0}{\partial\epsilon}\right).
    \label{eq:common_energy_integral}
\end{equation}
To evaluate this integral, we first perform an integration by
parts,
\begin{equation}
\begin{aligned}
\mathcal{I}(T_0,\epsilon_c)={}&-\left[\epsilon(\epsilon-\epsilon_c)^2f^0(\epsilon)\right]_0^\infty+\int_0^\infty d\epsilon\,f^0(\epsilon) \frac{\partial}{\partial\epsilon}\left[\epsilon(\epsilon-\epsilon_c)^2\right].
\end{aligned}
\label{eq:thermal_integral_by_parts}
\end{equation}
The boundary contribution vanishes at the lower limit due to the explicit factor of $\epsilon$ and at the upper limit due to the exponential suppression of the Fermi-Dirac distribution. Consequently, Eq.~\eqref{eq:thermal_integral_by_parts} reduces to
\begin{equation}
\begin{aligned}
\mathcal{I}(T_0,\epsilon_c)&=\int_0^\infty d\epsilon\,   \frac{3\epsilon^2-4\epsilon_c\epsilon+\epsilon_c^2}    {e^{(\epsilon-\epsilon_c)/T_0}+1}\\&=3\mathcal{I}_2-4\epsilon_c\mathcal{I}_1+\epsilon_c^2\mathcal{I}_0.
\end{aligned}
\label{eq:thermal_integral_expanded}
\end{equation}
where we decompose the above expression into three Fermi-Dirac integrals denoted as,
\begin{equation}
\mathcal{I}_n\equiv\int_0^\infty d\epsilon\,\frac{\epsilon^n}
{e^{(\epsilon-\epsilon_c)/T_0}+1},\qquad n=0,1,2
\label{eq:fermi_integral_definition}
\end{equation}
By utilizing the integral representation of the polylogarithm
function,
\begin{equation}
\operatorname{Li}_s(w)=\frac{w}{\Gamma(s)}\int_0^\infty dx\,
\frac{x^{s-1}}{e^x-w},\qquad \operatorname{Re}(s)>0,
\quad w\in\mathbb{C}\setminus[1,\infty),
\label{eq:polylog_integral_representation}
\end{equation}
where $\Gamma(s)$ denotes the Euler gamma function, the general Fermi-Dirac integral can be expressed as
\begin{equation}
\mathcal{I}_n=-T_0^{n+1}\Gamma(n+1)\operatorname{Li}_{n+1}
\left(-e^{\epsilon_c/T_0}\right).
\label{eq:general_fermi_polylog}
\end{equation}
Substituting Eq.~\eqref{eq:general_fermi_polylog} into Eq.~\eqref{eq:thermal_integral_expanded}, we arrive at
\begin{equation}
\begin{aligned}
\mathcal{I}(T_0,\epsilon_c)
=-6T_0^3\operatorname{Li}_3\left(-e^{\epsilon_c/T_0}\right)
+4\epsilon_cT_0^2 \operatorname{Li}_2\left(-e^{\epsilon_c/T_0}\right)+\epsilon_c^2T_0\ln\left(1+e^{\epsilon_c/T_0}\right).
\end{aligned}
\label{eq:exact_thermal_integral_polylog}
\end{equation}
With the solution given in \eqref{tau}, the longitudinal and thermal Hall conductivities are therefore
given by
\begin{equation}
\begin{aligned}
&\kappa_{11}=\kappa_{22}=\frac{g_s}{2\pi T_0}\frac{\tau}{1+4\Omega^2\tau^2} \mathcal{I}(T_0,\epsilon_c)\\&
 \kappa_{12}=-\kappa_{21}=\frac{g_s}{2\pi T_0} \frac{2\Omega\tau^2}{1+4\Omega^2\tau^2} \mathcal{I}(T_0,\epsilon_c).    
\end{aligned}
\label{eq:exact_kappa}
\end{equation}
This provides a closed analytical expression for the thermal conductivity tensor at arbitrary $T_0>0$ within the regime of validity of the semiclassical Boltzmann equation and the Born approximation for elastic impurity scattering. As a consistency check, let us consider the low-temperature
regime $T_0\ll\epsilon_c$, where the fermionic system is
strongly degenerate. In this limit, the energy integral
$I(T_0,\epsilon_c)$ can be evaluated analytically using
the Sommerfeld expansion. Defining
\begin{equation}
    \Phi(\epsilon)=\epsilon(\epsilon-\epsilon_c)^2,
\end{equation}
we obtain
\begin{equation}
    \begin{aligned}
        I(T_0,\epsilon_c)
        &=\int_0^\infty d\epsilon\,
        \Phi(\epsilon)
        \left(-\frac{\partial f^0}{\partial\epsilon}\right)
        \\
        &=\Phi(\epsilon_c)
        +\frac{\pi^2}{6}T_0^2
        \left.\frac{d^2\Phi}{d\epsilon^2}
        \right|_{\epsilon=\epsilon_c}
        +\mathcal{O}(T_0^4).
    \end{aligned}
\end{equation}
Since $\Phi(\epsilon_c)=0$ and
$\Phi''(\epsilon_c)=2\epsilon_c$, the leading contribution
to the energy integral is given by
\begin{equation}
    I(T_0,\epsilon_c)
    \simeq\frac{\pi^2}{3}\epsilon_c T_0^2.
\end{equation}
Substituting the above expression into the thermal
conductivity tensor, we obtain
\begin{equation}
    \begin{aligned}
        \kappa_{11}=\kappa_{22}
        &\simeq\frac{g_s\pi}{6}
        \frac{\epsilon_c\tau}{1+4\Omega^2\tau^2}\,T_0,
        \\
        \kappa_{12}=-\kappa_{21}
        &\simeq\frac{g_s\pi}{6}
        \frac{2\epsilon_c\Omega\tau^2}
        {1+4\Omega^2\tau^2}\,T_0.
    \end{aligned}
\end{equation}
Thus, for a temperature-independent impurity relaxation
time, both the longitudinal and transverse thermal
conductivities exhibit a linear dependence on temperature
in the degenerate regime. In particular, in the absence
of rotation, we recover
\begin{equation}
    \kappa_{11}\big|_{\Omega=0}
    \simeq\frac{g_s\pi}{6}\epsilon_c\tau T_0,
\end{equation}
which is consistent with the expected low-temperature
behavior of the electronic thermal conductivity of a
two-dimensional Fermi gas in the presence of elastic
impurity scattering.

An immediate consequence of Eq.~\eqref{eq:exact_kappa} is that the temperature and chemical potential dependence factorizes from the rotational dependence for an energy independent scattering time. In particular, the ratio of the transverse and longitudinal thermal conductivities is given by
\begin{equation}
\frac{\kappa_{12}}{\kappa_{11}}=2\Omega\tau.
\label{eq:exact_thermal_hall_ratio}
\end{equation}
Furthermore, the longitudinal conductivity is even under reversal of the angular velocity, whereas the transverse conductivity is odd. A rotating quasi-two-dimensional normal Fermi gas may provide a direct test of the predicted ratio in \eqref{eq:exact_thermal_hall_ratio}, when the trap compensates the centrifugal force and weak disorder is stationary in the rotating frame. Controlled rotation has been demonstrated for two fermionic atoms in an optical tweezer by Lunt et al. \cite{Lunt:2024vxs}. The transport prediction concerns a many-particle gas in the semiclassical regime could be experimentally accessible in the near future. A solid-state counterpart is a two-dimensional electron gas in a dilute \(\mathrm{Al}_x\mathrm{Ga}_{1-x}\mathrm{As}\) quantum well, where alloy disorder provides short-range scattering and the transport time can be extracted independently from the mobility \cite{Gardner2013}. Electron thermometry and thermal conductance measurements have also been demonstrated in GaAs/AlGaAs electron gas \cite{Mittal1994}. For a perpendicular magnetic field with unresolved Landau levels, the Lorentz force reproduces the Coriolis term under \(2\Omega\mapsto qB/m^\ast\), where \(q=-e\) and \(m^\ast\) is the band mass. The low-field slope of the electronic thermal Hall ratio, can therefore be compared with the transport time inferred from electrical measurements.
\section{Discussion and Outlook}\label{sec6}
In this work, we derived a Galilean covariant Boltzmann equation
for non-relativistic fermions coupled to a twistless torsional
Newton--Cartan (TTNC) background, starting from microscopic
non-equilibrium quantum field theory in the Schwinger--Keldysh
formalism. Our approach complements the frame-indifferent
kinetic theory developed in Ref.~\cite{Matus:2024kyg} by providing a microscopic
derivation of the kinetic equation through a covariant Wigner
transformation and a systematic gradient expansion of the
Keldysh equation. In particular, we demonstrated how the
twistless condition allows the particle equation of motion
to be recast in terms of an effective symmetric connection
that preserves the invariant spacetime volume measure.
This property plays a crucial role in extending the geometric
construction underlying the covariant Wigner transformation
to TTNC backgrounds. Within this framework, the spatial
variation of Luttinger's gravitational potential is naturally
encoded in the temporal torsion of the clock one-form,
providing a geometric description of the thermal driving
force. Furthermore, the microscopic origin of the collision
integral can be systematically traced back to the self-energies
of the underlying quantum field theory. As a concrete
application, we investigated thermal transport in a uniformly
rotating two-dimensional electron gas in the presence of weak
static disorder. Deriving the collision integral within the
Born approximation, we obtained closed analytical expressions
for both the longitudinal and transverse thermal conductivities
in the limit where the centrifugal force is compensated by
an external confining potential. An interesting consequence
of our analysis is the emergence of a thermal Hall response
induced by the Coriolis force, even in the absence of an
external magnetic field. In particular, for an energy-independent
impurity relaxation time $\tau$, the ratio of the transverse
and longitudinal thermal conductivities assumes the remarkably
simple form. The dependence on temperature and chemical potential
through the Fermi--Dirac distribution cancels identically
in this ratio. Moreover, the longitudinal conductivity is
even under reversal of the angular velocity, whereas the
thermal Hall conductivity is odd, reflecting the breaking
of time-reversal symmetry by rotation. These results establish
a direct connection between the geometric formulation of
thermal transport in TTNC spacetime and experimentally
accessible transport coefficients in rotating quantum systems.

A natural extension of the present work is the incorporation of electromagnetic gauge fields together with the TTNC background. Such a framework would allow a unified treatment of electrical, thermal, and thermoelectric transport phenomena in curved non-relativistic spacetimes. In particular, magnetothermal transport, thermal Hall effects, and Nernst-type responses in rotating systems could be investigated within a common geometric framework. These problems have attracted considerable attention in recent studies of Newton--Cartan geometry and non-relativistic effective field theories \cite{Jensen:2014aia, Geracie:2014nka}. For a single parabolic band with an energy independent relaxation time, the conventional Nernst response vanishes through the Sondheimer cancellation. An interesting question would therefore be whether energy-dependent scattering modifies this cancellation in a rotating TTNC background\cite{PhysRevLett.93.217002}. 

Another interesting direction concerns the hydrodynamic limit of the Galilean covariant Boltzmann equation derived in this work. The elastic electron- impurity scattering considered here
conserves particle number and energy while relaxing momentum. However, since elastic scattering redistributes particles
among states of the same energy, any isotropic distribution function is annihilated by the collision integral. Consequently,
impurity scattering alone is insufficient to establish local thermal equilibrium. A natural extension of the present framework would therefore be to incorporate momentum-conserving
electron-electron interactions and investigate the regime $\tau_{\mathrm{ee}}\ll\tau_{\mathrm{imp}}$, where $\tau_{\mathrm{ee}}$ and $\tau_{\mathrm{imp}}$ denote the
characteristic electron-electron and electron-impurity scattering times, respectively. In this regime, frequent electron-electron collisions establish local equilibrium, while impurity scattering provides a mechanism for momentum
relaxation on longer time scales. Taking appropriate moments
of the resulting Boltzmann equation and systematically
expanding about local equilibrium would allow us to derive
the hydrodynamic balance equations and constitutive relations
in a TTNC background. Such an analysis could provide a microscopic foundation for non-relativistic dissipative hydrodynamics in curved spacetime and elucidate the role of
temporal torsion in heat transport and entropy production \cite{Banerjee:2014mka, Mitra:2015twa, Poovuttikul:2019ckt}. In particular, it would be interesting to investigate how the thermal Hall response obtained in the present work
is modified in the interaction dominated hydrodynamic regime.

The present analysis is restricted to the linear-response regime and to the leading order gradient expansion of the Keldysh equation in a TTNC background. Extending the formalism to nonlinear response and strongly inhomogeneous thermal backgrounds may reveal genuinely geometric corrections to transport coefficients beyond the linear regime. Such effects could be relevant for systems driven far from equilibrium, where the geometric interpretation of temperature gradients may provide new theoretical insights. It would also be interesting to investigate transport in more general torsional NC geometries. The twistless condition ensures the integrability of the spatial distribution defined by the clock one-form, thereby admitting a local foliation of spacetime by spatial hypersurfaces. Relaxing this condition may uncover novel torsion-induced transport phenomena and deepen our understanding of non-relativistic kinetic theory in curved spacetime.

A further intriguing direction concerns possible connections with nonrelativistic higher-spin theories. Recent work has demonstrated that three-dimensional chiral massive higher-spin gravity admits a nonrelativistic formulation based on generalized NC geometric structures and associated gauge symmetries \cite{Mitra:2025vtd}. Since the covariant Boltzmann equation developed in the present work is formulated directly on a TTNC background, it provides a natural starting point for investigating kinetic and transport phenomena in the presence of higher-spin background fields. In particular, it would be interesting to understand whether higher-spin gauge fields give rise to generalized thermal currents, novel transport coefficients, or geometric responses beyond those captured by conventional mass and energy transport.

Finally, the microscopic formulation developed in this work allows for a systematic investigation of corrections beyond the semiclassical Boltzmann equation. In particular, retaining
higher-order terms in the gradient expansion of the covariant Moyal product would enable us to investigate how spacetime curvature and temporal torsion enter the kinetic equation beyond leading order. An independent extension concerns
relaxing the quasiparticle approximation by retaining the finite spectral width of the Green functions and accounting for off-shell contributions to the collision integral.
Together with the inclusion of interaction-induced self-energies beyond the Born approximation, such an analysis could provide insights into thermal transport in strongly interacting
systems, particularly in regimes where the quasiparticle description ceases to be reliable.
A more immediate extension of our thermal transport calculation
would be to investigate the consequences of an energy-dependent
scattering time $\tau(\epsilon)$, as may arise from finite-range
impurity scattering. In this case, the energy dependence of
the relaxation time prevents the factorization of the thermal
and rotational contributions to the conductivity tensor.
In particular, in the weak-rotation limit, the longitudinal
and transverse thermal conductivities probe different moments
of the relaxation time, yielding
\begin{equation}
    \frac{\kappa_{12}}{\kappa_{11}}
    =
    2\Omega
    \frac{
    \displaystyle\int_0^\infty d\epsilon\,
    \epsilon(\epsilon-\epsilon_c)^2\tau^2(\epsilon)
    \left(-\frac{\partial f^0}{\partial\epsilon}\right)
    }{
    \displaystyle\int_0^\infty d\epsilon\,
    \epsilon(\epsilon-\epsilon_c)^2\tau(\epsilon)
    \left(-\frac{\partial f^0}{\partial\epsilon}\right)
    }
    +\mathcal{O}(\Omega^3).
\end{equation}
Consequently, the thermal Hall angle may acquire a nontrivial
dependence on both temperature and chemical potential.
Investigating this dependence could provide a means of
distinguishing between different microscopic scattering
mechanisms through thermal transport measurements in
rotating quantum systems.
\section{Acknowledgement}
AM would like to thank Ki-Seok Kim for useful discussions and acknowledges the hospitality of POSTECH and APCTP, South Korea, where part of this work was done during a BK21 academic visit program. KP expresses his indebtedness to Lars Fritz who stimulated his interest in kinetic theory and Keldysh formalism. Part of this project was carried out in Dresden, where KP acknowledges helpful discussions with Tobias Meng. Furthermore, KP would like to thank discussions and former collaborations on the relevant projects with  Henk Stoof, Tim Ludwig, Emanuele di Salvo, Pedro Cosme, Adrien Reigruber, Maksim Ulybyshev, Fakher Assaad, Johannes Hofmann, Atsuo Shitade, and Pawel Matus. This research project was supported by the Faculty of Science, Mahidol University and the Centre for Theoretical Physics \& Natural
Philosophy, Mahidol University, Nakhonsawan Campus.
\appendix
\section{Volume preservation by the effective connection in a TTNC background}
\label{app:volume_preservation_TTNC}

In this appendix, we establish that the effective connection
governing the motion of a non-relativistic particle in a
TTNC background preserves
the invariant spacetime volume measure discussed in Eq.~\eqref{invvolume} where $\mathfrak{e}=\sqrt{\det(\tau_\mu\tau_\nu+h_{\mu\nu})}$.
This identity plays an important role in the derivation of
the Boltzmann equation, as it ensures the cancellation of
the measure-dependent terms arising from the Wigner
transformation of the horizontal derivative. Contracting the upper index with the second lower index
of the connection in \eqref{TTNCconnection}, we obtain
\begin{equation}
    \begin{aligned}
        {\Gamma}^{\beta}_{\alpha\beta}
        ={}&-\hat{v}^{\beta}\partial_\alpha\tau_\beta
        +\frac{1}{2}h^{\beta\sigma}
        \left(
        \partial_\alpha\bar{h}_{\beta\sigma}
        +\partial_\beta\bar{h}_{\alpha\sigma}
        -\partial_\sigma\bar{h}_{\alpha\beta}
        \right)
        \\
        ={}&-\hat{v}^{\beta}\partial_\alpha\tau_\beta
        +\frac{1}{2}h^{\beta\sigma}
        \partial_\alpha\bar{h}_{\beta\sigma},
    \end{aligned}
\end{equation}
where the last two terms in the parenthesis cancel owing
to the symmetry of $h^{\beta\sigma}$. Substituting
Eq.~\eqref{eq:vhat}, we find
\begin{equation}
    \begin{aligned}
        {\Gamma}^{\beta}_{\alpha\beta}
        ={}&-v^\beta\partial_\alpha\tau_\beta
        +h^{\beta\sigma}A_\sigma\partial_\alpha\tau_\beta
        +\frac{1}{2}h^{\beta\sigma}
        \partial_\alpha h_{\beta\sigma}
        \\
        &-\frac{1}{2}h^{\beta\sigma}
        \left(
        A_\sigma\partial_\alpha\tau_\beta
        +\tau_\beta\partial_\alpha A_\sigma
        +A_\beta\partial_\alpha\tau_\sigma
        +\tau_\sigma\partial_\alpha A_\beta
        \right).
    \end{aligned}
\end{equation}
Using the orthogonality condition
$h^{\beta\sigma}\tau_\beta=0$, together with the symmetry
of the inverse spatial metric, all the gauge field dependent
contributions cancel, yielding
\begin{equation}
    \label{eq:app_trace_NC_connection}
    {\Gamma}^{\beta}_{\alpha\beta}
    =-v^\beta\partial_\alpha\tau_\beta
    +\frac{1}{2}h^{\beta\sigma}
    \partial_\alpha h_{\beta\sigma}.
\end{equation}
To relate the above expression to the invariant volume
measure, we introduce an auxiliary non-degenerate metric
\begin{equation}
    \gamma_{\mu\nu}=\tau_\mu\tau_\nu+h_{\mu\nu},
    \qquad
    \gamma^{\mu\nu}=v^\mu v^\nu+h^{\mu\nu},
\end{equation}
satisfying $\gamma^{\mu\rho}\gamma_{\rho\nu}
=\delta^\mu_\nu$, as follows from the defining relations
of NC geometry. Using Jacobi's formula for the
derivative of a determinant, we obtain
\begin{equation}
    \begin{aligned}
        \partial_\alpha\ln \mathfrak{e}
        &=
        \frac{1}{2}\gamma^{\beta\sigma}
        \partial_\alpha\gamma_{\beta\sigma}
        \\
        &=
        \frac{1}{2}
        \left(v^\beta v^\sigma+h^{\beta\sigma}\right)
        \left(
        \tau_\sigma\partial_\alpha\tau_\beta
        +\tau_\beta\partial_\alpha\tau_\sigma
        +\partial_\alpha h_{\beta\sigma}
        \right)
        \\
        &=-v^\beta\partial_\alpha\tau_\beta
        +\frac{1}{2}h^{\beta\sigma}
        \partial_\alpha h_{\beta\sigma}
        +\frac{1}{2}v^\beta v^\sigma
        \partial_\alpha h_{\beta\sigma}.
    \end{aligned}
\end{equation}
The last term vanishes identically. Indeed, differentiating
the orthogonality condition $h_{\beta\sigma}v^\sigma=0$
and subsequently contracting with $v^\beta$, we find
\begin{equation}
    v^\beta v^\sigma\partial_\alpha h_{\beta\sigma}
    =-v^\beta h_{\beta\sigma}\partial_\alpha v^\sigma
    =0.
\end{equation}
leading to,
\begin{equation}
    \label{eq:app_derivative_volume}
    \partial_\alpha\ln \mathfrak{e}
    =-v^\beta\partial_\alpha\tau_\beta
    +\frac{1}{2}h^{\beta\sigma}
    \partial_\alpha h_{\beta\sigma}.
\end{equation}
Comparing Eqs.~\eqref{eq:app_trace_NC_connection}
and~\eqref{eq:app_derivative_volume}, we arrive at
\begin{equation}
    \label{eq:app_NC_trace_identity}
   {\Gamma}^{\beta}_{\alpha\beta}
    =\partial_\alpha\ln \mathfrak{e}
\end{equation}
We emphasize that the above identity holds for arbitrary
temporal torsion, since the twistless condition has not
been invoked in its derivation. Imposing the twistless condition, which allows us to
express the temporal torsion in terms of the acceleration
one-form $a_\mu$, we can obtain,
\begin{equation}
    \begin{aligned}
        {\Gamma}^{\beta}_{\beta\alpha}
        -{\Gamma}^{\beta}_{\alpha\beta}
        &=-\hat{v}^{\beta}
        \left(\partial_\beta\tau_\alpha
        -\partial_\alpha\tau_\beta\right)
        \\
        &=-\hat{v}^{\beta}
        \left(a_\beta\tau_\alpha-a_\alpha\tau_\beta\right)
        \\
        &=-\tau_\alpha\hat{v}^{\beta}a_\beta-a_\alpha,
    \end{aligned}
\end{equation}
where we have used $\hat{v}^{\beta}\tau_\beta=-1$.
Combining the above expression with
Eq.~\eqref{eq:app_NC_trace_identity}, we obtain
\begin{equation}
 {\Gamma}^{\beta}_{\beta\alpha}
    =\partial_\alpha\ln \mathfrak{e}
    -a_\alpha-\tau_\alpha\hat{v}^{\beta}a_\beta.
\end{equation}
The symmetrized connection is therefore given by
\begin{equation}
    \label{eq:app_symmetric_connection_trace}
    \begin{aligned}
      {\Gamma}^{\beta}_{(\alpha\beta)}
        &=
        \frac{1}{2}
        \left(
        \widetilde{\Gamma}^{\beta}_{\alpha\beta}
        +\widetilde{\Gamma}^{\beta}_{\beta\alpha}
        \right)
        \\
        &=\partial_\alpha\ln \mathfrak{e}
        -\frac{1}{2}
        \left(a_\alpha
        +\tau_\alpha\hat{v}^{\beta}a_\beta\right).
    \end{aligned}
\end{equation}
Thus, symmetrization of the TTNC connection introduces an additional contribution to its
trace proportional to the acceleration one-form.

Let us now consider the effective connection appearing
in the geodesic equation in a TTNC background,
\begin{equation}
    \label{eq:app_effective_connection}
    \Gamma^{\lambda}_{\mathrm{eff}\,\mu\nu}
    =\widetilde{\Gamma}^{\lambda}_{(\mu\nu)}
    +\frac{1}{2}h^{\lambda\sigma}
    a_\sigma\bar{h}_{\mu\nu}.
\end{equation}
Using $h^{\beta\sigma}\bar{h}_{\alpha\beta}=\delta^\sigma_\alpha
+\tau_\alpha\hat{v}^\sigma$, the contribution of the second term in
Eq.~\eqref{eq:app_effective_connection} to the trace of
the effective connection becomes
\begin{equation}
    \label{eq:app_acceleration_contribution}
    \frac{1}{2}h^{\beta\sigma}a_\sigma
    \bar{h}_{\alpha\beta}
    =\frac{1}{2}
    \left(a_\alpha+\tau_\alpha\hat{v}^\sigma a_\sigma\right).
\end{equation}
Finally, combining Eqs.~\eqref{eq:app_symmetric_connection_trace}
and~\eqref{eq:app_acceleration_contribution}, we obtain
\begin{equation}
    \begin{aligned}
        (\Gamma^{\beta}_{\alpha\beta}){}_{\mathrm{eff}}
        &=
        \widetilde{\Gamma}^{\beta}_{(\alpha\beta)}
        +\frac{1}{2}h^{\beta\sigma}
        a_\sigma\bar{h}_{\alpha\beta}
        \\
        &=\partial_\alpha\ln \mathfrak{e}
        -\frac{1}{2}
        \left(a_\alpha+\tau_\alpha\hat{v}^\beta a_\beta\right)
        +\frac{1}{2}
        \left(a_\alpha+\tau_\alpha\hat{v}^\beta a_\beta\right)
        \\
        &=\partial_\alpha\ln \mathfrak{e}.
    \end{aligned}
\end{equation}
The acceleration-dependent contribution to the effective
connection precisely cancels the additional term arising
from the symmetrization of the torsional connection,
thereby establishing the desired identity
\begin{equation}
    \label{eq:app_volume_preservation_final}
    (\Gamma^{\beta}_{\alpha\beta})_{\mathrm{eff}}
    =\frac{1}{\mathfrak{e}}\partial_\alpha \mathfrak{e}.
\end{equation}
Since $\mathfrak{e}$ is a scalar density of weight one,
Eq.~\eqref{eq:app_volume_preservation_final} implies that
the effective connection preserves the invariant volume
measure,
\begin{equation}
    \nabla^{\mathrm{eff}}_\alpha \mathfrak{e}
    =\partial_\alpha \mathfrak{e}
    -\Gamma^{\beta}_{\mathrm{eff}\,\alpha\beta}e
    =0.
\end{equation}
Furthermore, owing to the symmetry of the effective
connection, the covariant divergence of an arbitrary
vector field $V^\mu$ can be expressed as
\begin{equation}
    \nabla^{\mathrm{eff}}_\mu V^\mu
    =\frac{1}{\mathfrak{e}}\partial_\mu(\mathfrak{e}V^\mu).
\end{equation}
This property allows us to perform the integration by
parts required in the derivation of the covariant
Boltzmann equation without introducing additional
contributions from the spacetime volume measure.

We conclude with a remark concerning the compatibility
of the effective connection with the clock one-form.
Using Eq.~\eqref{eq:app_effective_connection}, together
with the orthogonality condition $h^{\mu\nu}\tau_\nu=0$,
we obtain
\begin{equation}
    \begin{aligned}
        \nabla^{\mathrm{eff}}_\mu\tau_\nu
        &=\partial_\mu\tau_\nu
        -(\Gamma^{\lambda}_{\mu\nu})_{\mathrm{eff}}\tau_\lambda
        \\
        &=\partial_\mu\tau_\nu
        -\partial_{(\mu}\tau_{\nu)}
        \\
        &=\frac{1}{2}
        \left(\partial_\mu\tau_\nu-\partial_\nu\tau_\mu\right)
        \\
        &=\frac{1}{2}
        \left(a_\mu\tau_\nu-a_\nu\tau_\mu\right).
    \end{aligned}
\end{equation}
Thus, although the effective connection is symmetric and
preserves the invariant spacetime volume measure, it fails
to preserve the clock one-form whenever the temporal
torsion is nonvanishing. This distinction is important in
interpreting the geometric role of the effective connection
that emerges from the particle worldline action.

\bibliography{references.bib}
\end{document}